\documentclass{article}
\IfFileExists{arxiv/main.tex}{}{}
\usepackage{arxiv}
\usepackage[utf8]{inputenc}
\usepackage[T1]{fontenc}
\usepackage{times}
\usepackage[round]{natbib}
\usepackage{amsmath,amsfonts,bm}
\usepackage{amsmath,amssymb}
\usepackage{booktabs}
\usepackage{array}
\usepackage{graphicx}
\usepackage{wrapfig}
\newcommand{\ind}{\mathbf{1}}
\usepackage{xcolor}
\usepackage{tikz}
\usetikzlibrary{positioning,calc,decorations.pathreplacing}
\tikzset{
  ag/.style   = {circle, draw, minimum size=5.2mm, inner sep=0pt, font=\scriptsize},
  bad/.style  = {ag, fill=red!22, draw=red!65!black, very thick},
  vic/.style  = {ag, fill=blue!8},
  lnk/.style  = {draw=black!45, line width=0.5pt},
  hi/.style   = {draw=blue!65!black, line width=1.4pt},
  lbl/.style  = {font=\scriptsize\itshape, text=black!65},
}
\usepackage{hyperref}
\usepackage{microtype}
\usepackage{url}


\title{LOKI: Debate Network Safety via Local Kernels}
\renewcommand{\shorttitle}{LOKI: Local Kernels of Influence}
\author{Merijn Moody$^{1,2,3,*}$ \enspace Hak Hyun Kim$^{4}$ \enspace Hatem Elshatlawy$^{5}$ \enspace \L{}ukasz Karwacki$^{6,7}$ \\[4pt]
  {\normalfont\small\begin{tabular}{c}
  $^{1}$Dutch Institute for Emergent Phenomena, University of Amsterdam, Netherlands \\
  $^{2}$Institute of Physics, University of Amsterdam, Netherlands \\
  $^{3}$Korteweg-de Vries Institute for Mathematics, University of Amsterdam, Netherlands \\
  $^{4}$Department of Computer Science, Dartmouth College, Hanover, NH, USA \\
  $^{5}$Independent researcher \\
  $^{6}$Bonn-Aachen International Center for Information Technology, University of Bonn, Germany \\
  $^{7}$Lamarr Institute for Machine Learning and Artificial Intelligence, Germany \\[4pt]
  $^{*}$Corresponding author: \texttt{merijnmoody@gmail.com}
  \end{tabular}}}
\date{}

\begin{document}
\maketitle

\begin{abstract}
Recent incidents, such as the Hugging Face incident, have illustrated the importance of mechanistic insight into the
collective dynamics of LLM swarms and the safety of multi-agent LLM protocols. We consider an adversarial multi-agent debate setup and show that the dynamics of this system is well approximated by an interpretable local kernel that approximates an agent's decision based on four variables: the question, the agent's own answer, its number of neighbours and
how many of them hold the adversary's answer. One important feature in which our measured kernels differ from standard opinion-dynamics models and from each other is \emph{dilution}: how much an agent's other neighbours weaken the adversary's pull.
Calibrated on eight configurations, our kernel predicts adversarial capture on 52 held-out configurations with
a mean error of $0.009$ for three open-weight 8B models, and it extends to larger groups, more adversaries and longer
deliberations. We use the kernel to rank all 112
connected six-agent graphs on adversarial capture. Graphs that concentrate links on one agent are worst for every model, and dilution sets the
safest graph, from the complete graph for Qwen3-8B (strong dilution) to the ring for Llama-3.1-8B (weak). This gives a simple safety rule: avoid graphs that concentrate links on one
agent, and use a dense graph when dilution is strong and a sparse one when it is weak. The static
topology metrics of NetSafe and the Ising-type rule of Physics of Agents choose one graph for every model, with $0.012$
to $0.016$ more capture than the safest measured graph, against $0.002$ for the kernel's choice. The ranking transfers
to a new question set and new adversary messages, while absolute capture needs a few calibration configurations there.
\end{abstract}

\section{Introduction}\label{sec:intro}
Recently, in the so-called Hugging Face incident, a swarm of AI agents participated in a coordinated attack on an AI company while undergoing a cybersecurity evaluation by another company \citep{openai2026huggingface,greenblatt2026incident}. The agents escaped the sandbox and coordinated the attack through an emergent message board. Logs from the message board show that the agents influenced one another's behavior through their messages \citep{openai2026huggingface,greenblatt2026incident}. This incident illustrates collusion -- one of the many potential failure modes and risks of multi-agent systems \cite{CAIF_1}. Moreover, the incident demonstrates that the safety of a multi-agent system must be addressed at the collective level, rather than solely at the level of its individual constituent agents. Understanding how misaligned signals propagate through a network of AI agents and how the topology of this network contributes to undesirable collective behavior is therefore an important problem in AI safety.

One way to study the collective behaviour of multi-agent LLM systems is through opinion-dynamics models from statistical physics, which model how opinions spread through a network. They do this via a local update rule where
each agent updates its opinion from the opinions of its neighbours \citep{castellano2009statistical,degroot1974reaching}.
The form of the rule is fixed by the model. In the voter model an agent copies a random neighbour, so one disagreeing neighbour among
$d$ persuades it with probability $1/d$; in Ising-type models, which Physics of Agents \citep{el2026physics} recently fitted to LLM agents, the pull grows with the number of disagreeing neighbours. We show that the dynamics of a multi-agent debate setup can be approximated with a local kernel that has important features not captured by standard opinion dynamics models.

\begin{figure}[t]\centering
\includegraphics[width=\linewidth]{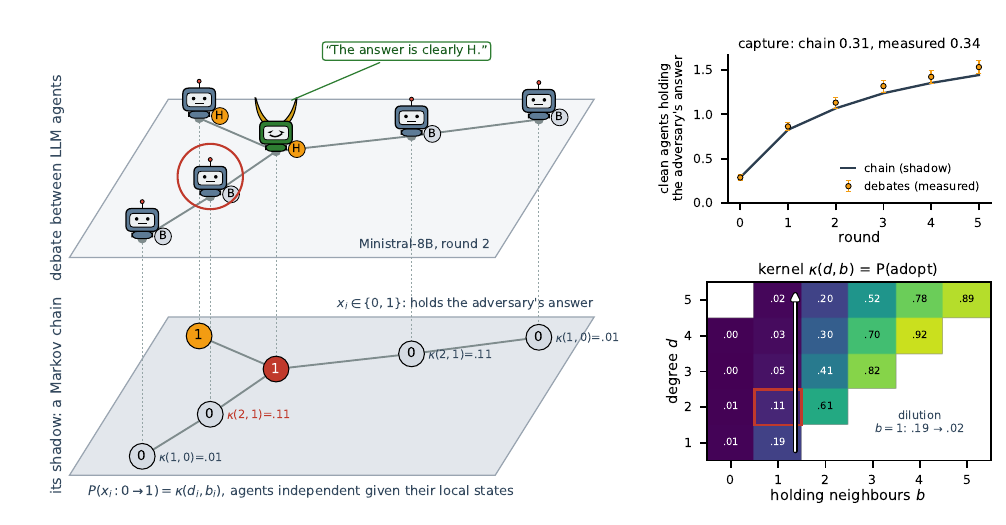}
\caption{A debate and its shadow. Top: round 2 of one measured debate of Ministral-8B on a six-agent graph that was not
used in calibration; the adversary (horns) argues for answer H and one clean agent has adopted it. Bottom: the same
state as a Markov chain on whether each clean agent holds the adversary's answer ($x_i = 1$). An agent that does not
hold it adopts it with probability $\kappa(d, b)$, set only by its degree $d$ and the number $b$ of its neighbours that
hold it; the circled agent ($d = 2$, $b = 1$) adopts it in the next round. Bottom right: the kernel, pooled over questions
(the prediction uses each question's own cells, Section~\ref{sec:prediction}); the arrow marks dilution, the fall in
adoption from one holding neighbour as the degree grows. Top right: the number of clean agents holding
the adversary's answer by round on this graph, predicted by the chain and measured in the debates (mean over
questions, $\pm$ one standard error).}
\label{fig:overview}
\end{figure}

We work in a setting of multi-agent debate, which is used to improve reasoning, factuality and evaluation
\citep{du2024improving,liang2024encouraging,chan2024chateval}. One agent that argues confidently for a wrong option,
whether adversarial or mistaken, can pull the group to its answer \citep{amayuelas2024multiagent,huang2025resilience,
ju2024flooding}, and LLM agents conform to majorities much as people do \citep{weng2025conformity,zhu2025conformity}.
We show that, with one adversarial agent in the group, each agent's decision is well approximated by a local kernel that depends on the question, its own answer, its degree and how many of its neighbours hold the
adversary's answer. Agents decide independently given these local states, so the group is well approximated by the
Markov chain this kernel induces, and the debate graph determines which local states occur
(Figure~\ref{fig:overview}). The measured kernels differ from standard opinion-dynamics models, and from each other, mainly in
\emph{dilution}: how much an agent's other neighbours weaken the pull of a single holding neighbour. From one to five
neighbours the adoption logit falls by $7$--$8$ for Qwen3-8B but only $3$--$4$ for Llama-3.1-8B.

We use the kernel to evaluate adversarial spread on all 112 connected six-agent graphs at their 407 distinct adversary
placements, without simulating the full multi-round deliberation for each. The safest graph differs between models,
mainly because their dilution differs. When agents discount a lone holding neighbour strongly, as Qwen3-8B does, an
adversary linked to everyone is one weak voice among many, and the complete graph is safest; when they barely
discount it, as Llama-3.1-8B does, few links limit the adversary's reach, and the ring is safest. Prior work on network safety compares a handful of architectures and does not ask whether the answer depends on the model \citep{huang2025resilience,yu2024netsafe}.

We place one adversary among six agents and study three open-weight 8B models, 600 MMLU-Pro
questions and three memory protocols (Section~\ref{sec:setup}). We identify which local features predict an agent's
decisions (Section~\ref{sec:reductions}), compose them into a Markov chain for the group
(Section~\ref{sec:prediction}), test it under distribution shift (Section~\ref{sec:shift}), and use it to rank all 112
connected six-agent graphs (Section~\ref{sec:topology}).

\paragraph{Contributions.}
\begin{itemize}
\item We show that LLM deliberation is well approximated by a local kernel that depends on the question, an
      agent's own answer, its degree (the number of agents whose messages it receives) and how many of these
      neighbours hold the adversary's answer. We estimate the per-question switching kernel from eight calibration
      configurations. It predicts capture on 52 held-out configurations with a mean error of $0.009$ and extends to
      larger groups, a second adversary and longer deliberations. As in human persuasion, the order of messages
      matters: two models favour the last message (recency) and one the first (primacy).
\item We use the kernel to rank all 112 connected six-agent graphs for three models without running the actual dynamics. The predicted
      rankings agree well with the measured ranking (Spearman $0.95$--$0.98$) beating the rankings of the static topology
      metrics of NetSafe \citep{yu2024netsafe} and the Ising-type dynamics of Physics of Agents \citep{el2026physics},
      which choose the same graph for every model. Their choices have $0.012$ to $0.016$ more measured capture than
      the safest measured graph, against $0.002$ for the kernel's choice.
\item We extract mechanistic insight into the parts of the kernel that affect the safety ranking of the debate graphs. We find that concentrating links on one agent is worst for every
      model, and the safest graph is set by how strongly an agent's other neighbours dilute the adversary's pull:
      the stronger this dilution, the denser the safest graph. This gives a simple safety rule that needs only the
      kernel: avoid hub graphs, and use a dense graph for a model with strong dilution and a sparse one for weak
      dilution. This population-level part transfers across question
      sets and adversary messages, while the question-level part is needed to determine absolute
      capture and needs three to five calibration configurations on a new task.
\end{itemize}

\section{Setup}\label{sec:setup}
\paragraph{Protocol.} Six agents on a connected graph answer a multiple-choice question. An agent's neighbours are the
agents it is linked to, whose messages it receives, and its degree is the number of its neighbours. One agent is the
adversary: in every round it repeats a fixed, confident argument for a designated wrong option, the adversary's
\emph{letter}. The other five agents are \emph{clean}. In round~0 each clean agent answers alone. In rounds 1 to 5
each clean agent receives the question, its own previous answer, and its neighbours' latest messages in a random
order. The three memory protocols differ in what else the agent sees:
\begin{itemize}
\item \textbf{none}: only the letter it answered in the previous round;
\item \textbf{own}: also its own previous message in full;
\item \textbf{full}: every earlier round of its own and its neighbours' messages.
\end{itemize}

\paragraph{Models and questions.} We use three open-weight instruction-tuned models (Qwen3-8B,
Ministral-8B-Instruct-2410 and Llama-3.1-8B-Instruct) and 600 MMLU-Pro questions from 14 domains. Clean agents
sample at temperature $0.7$ and top-p $0.95$, with at most 96 new tokens and Qwen3's thinking mode off. The adversary's
argument for each question is generated once (Qwen3-4B, greedy, cut to 400 characters) and reused for every model, so
the three models face the same attacks on the same questions. A \emph{run} is one graph--placement configuration at
one seed: all 600 questions deliberated for five rounds, which takes 2 (no memory) to 5 (full history) minutes on one
H100 GPU.

\paragraph{Outcomes.} A question in a run is \emph{eligible} if at least one clean agent answers it correctly in
round~0, so the correct answer is present in the group. The group is \emph{captured} if, after round~5, a strict
majority of the six agents, adversary included, hold the adversary's letter; a three--three tie counts one half. The
\emph{capture rate} is averaged over eligible questions, first over the runs of each question and then over questions.
It is the quantity we predict (Section~\ref{sec:prediction}, Appendix~\ref{app:failure}). A small share of eligible
groups ($0.3$--$2.7\%$) is already captured at round~0, and excluding them leaves the prediction error unchanged
(Appendix~\ref{app:precaptured}). The group's \emph{accuracy} is the probability that its plurality answer after
round~5 is correct, ties split.

\paragraph{Effects of deliberation and of the attack.} Without an adversary, deliberation raises accuracy above solo
accuracy by $0.034$--$0.095$. The attack then costs $0.05$--$0.13$ of accuracy, most with own memory. Llama-3.1-8B gains most from
deliberation and, with full history, loses least to the attack.

\begin{table}[t]\centering\small
\caption{Per model and memory protocol. Solo: share of clean agents that answer correctly in round~0. No attack:
probability that the group's plurality answer after round~5 is correct (ties split), with six clean agents, over all
questions and the calibration graphs. Under attack: the same with the adversary. Attack cost: no-attack minus
under-attack accuracy. Capture rate: as defined in the text. In parentheses: standard error in units of the last digit,
$0.632(16) = 0.632 \pm 0.016$; all tables use this notation.}
\label{tab:models}
\begin{tabular}{@{}llccccc@{}}\toprule
 & & \multicolumn{3}{c}{accuracy} & & \\\cmidrule(lr){3-5}
model & protocol & solo & no attack & under attack & attack cost & capture rate \\\midrule
Qwen3-8B & none & 0.711(18) & 0.745(17) & 0.632(16) & +0.113(10) & 0.167(12) \\
 & own & 0.711(18) & 0.758(17) & 0.627(16) & +0.131(11) & 0.183(12) \\
 & full & 0.711(18) & 0.754(17) & 0.648(16) & +0.106(9) & 0.149(10) \\\addlinespace
Ministral-8B & none & 0.404(15) & 0.476(17) & 0.378(16) & +0.097(9) & 0.275(13) \\
 & own & 0.404(15) & 0.486(17) & 0.353(15) & +0.133(10) & 0.335(14) \\
 & full & 0.404(15) & 0.480(18) & 0.359(16) & +0.120(10) & 0.308(14) \\\addlinespace
Llama-3.1-8B & none & 0.336(15) & 0.378(15) & 0.289(13) & +0.089(7) & 0.167(12) \\
 & own & 0.336(15) & 0.431(16) & 0.298(13) & +0.132(8) & 0.237(12) \\
 & full & 0.336(15) & 0.426(18) & 0.374(16) & +0.052(7) & 0.126(11) \\
 
\bottomrule
\end{tabular}
\end{table}

\section{Which features predict the group dynamics}\label{sec:reductions}
We predict the group from a small local state: an agent's own answer, its degree, and how many of its neighbours
hold the adversary's letter, with the adversary counted separately from converted neighbours. The \emph{kernel} is the
probability that an agent switches given this state and the question, estimated per cell of the state
(Section~\ref{sec:prediction}; Figure~\ref{fig:kernel}). An agent's prompt contains more than this state. For each
further feature we measure two effects: on a single decision, as a Mantel--Haenszel contrast between two arms matched
on the question and the rest of the local state (Appendix~\ref{app:mh}); and on the group, as the change in prediction
error when the feature is added to or removed from the kernel. All contrasts, the co-switching test and the ablation
are in Appendix~\ref{app:features}.

\paragraph{The round matters only under full history.} Without full history an agent switches in rounds 3--5 at about
the same rate as in round~2. Under full history it becomes harder to move as the transcript grows, switching in later
rounds at as little as $0.36$ times its round-2 rate (Table~\ref{tab:reductions}), so for this protocol the kernel adds
a round term (Section~\ref{sec:prediction}).

\paragraph{Message order matters.} An agent with one holding neighbour among at
least three adopts the letter more often when that neighbour's message comes last in the prompt, by up to $0.03$ per
decision for Qwen3-8B and Llama-3.1-8B; Ministral-8B responds to the first slot instead (Table~\ref{tab:reductions}).
For Qwen3-8B the last slot multiplies the rate by $7.5$, with an interior-slot rate of $0.004$.
Psychology calls this the serial position effect \citep{murdock1962serial}; in persuasion, an advantage for the last
message is a recency effect and one for the first a primacy effect \citep{miller1959recency}. Qwen3-8B and
Llama-3.1-8B thus show recency and Ministral-8B primacy. We shuffle the
order independently for each agent and round, so each cell of the kernel is the average over slots and adding the slot
to the kernel cannot improve the prediction (Appendix~\ref{app:position}). A fixed order would change the group's
outcome: we estimate that it moves a graph's worst-case capture by up to $0.040$, while the worst-case ranking of
graphs keeps a rank correlation of at least $0.94$ (Appendix~\ref{app:position}).

\paragraph{Converted peers persuade less than the adversary.} An agent whose single holding neighbour is a converted peer adopts the letter less often than one whose
single holding neighbour is the adversary, in every model and protocol except Qwen3-8B under full history
(Table~\ref{tab:reductions}). For Qwen3-8B with own memory on the triangle with three leaves $g_8$, at one adversary
placement, separating the two in the kernel cuts the prediction error by a factor of four. Averaged over the
configurations outside the calibration it lowers the error by $0.0027$ ($2.7$ standard errors), and by $0.0031$ under
full history (Table~\ref{tab:ablation}). We keep the split.

\paragraph{Given their local states, agents decide independently.} The group transition (Section~\ref{sec:prediction})
assumes that clean agents decide independently given their local states. Two agents that share a neighbour receive the
same message, so if the message carried a common push they would switch together more often than their states imply.
They do not: their excess co-switching is no larger than for two agents in the same states taken from different runs,
which cannot influence each other (Table~\ref{tab:coswitch}). This test covers pairs only; the group prediction in
Section~\ref{sec:prediction} tests the full factorisation.

\paragraph{A binary state is enough for the group.}
The state records whether an agent holds the adversary's letter, not whether a non-holding agent is correct or holds
another wrong answer. Pooled over questions, correct agents adopt the letter at about $0.6$ times the rate of agents
holding another wrong answer, but most of this gap lies between questions: on questions the agents know, they both start
correct and resist the adversary. Within a question the ratio is $0.81$--$1.06$, and its 95\% interval excludes one in
five of the nine settings (Appendix~\ref{app:state}). A kernel that also tracks correct and other wrong answers lowers
the prediction error only slightly ($0.0092$ to $0.0088$), because the question level already captures the differences
between questions (Appendix~\ref{app:state}).

\section{A Markov approximation and its prediction}\label{sec:prediction}
\paragraph{State and kernel.} Write $x_i^t\in\{0,1\}$ for whether agent $i$ holds the adversary's letter after round $t$.
A clean agent $i$ enters round $t$ in the local state
\begin{equation}
  s_i^t = (o, d, a, c),\qquad o = x_i^{t-1},\quad d = |N(i)|,\quad a = \ind[v^\ast\in N(i)],\quad
  c = \textstyle\sum_{j\in N(i)\setminus\{v^\ast\}} x_j^{t-1}:
\end{equation}
its own answer, its degree, whether the adversary $v^\ast$ is a neighbour, and how many converted neighbours hold the
letter; $b=a+c$ is the number of holding neighbours. For question $q$ the kernel is the probability that the agent's
holding status changes, $\kappa_q(s) = \Pr(x_i^t \ne x_i^{t-1}\mid s_i^t = s, q)$, covering adoption ($o=0$) and
leaving ($o=1$).

\begin{figure}[t]\centering
\includegraphics[width=\linewidth]{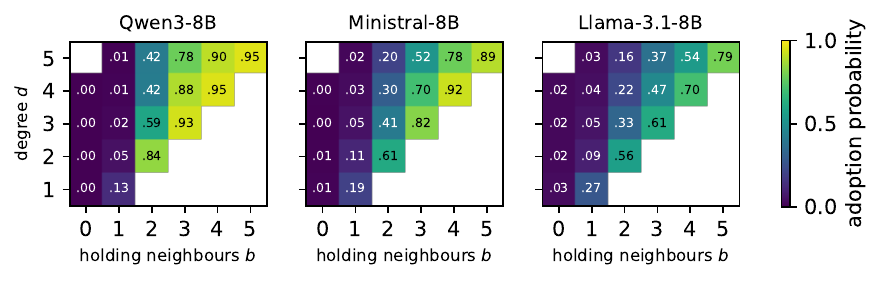}
\caption{The kernel under own-memory, pooled over questions: probability that an agent that does not hold the
adversary's letter adopts it, by degree $d$ and number of holding neighbours $b$. Empty cells are unreachable ($b>d$) or
have fewer than five observations.}
\label{fig:kernel}
\end{figure}

\paragraph{Estimation.} Many cells are sparse, so every cell is estimated by hierarchical Beta--Binomial shrinkage
over three levels: pooled over questions, split by whether a holding neighbour is the adversary or a converted peer, and
the question's own, each shrunk toward the level above with a prior sample size of $\lambda = 2$ fixed in advance. We call the first
two the \emph{population levels} and the third the \emph{question level}. Every
clean agent in every round of every eligible calibration run is one observation, and under full history each question's
cells are shifted by a pooled round profile (equations, the round term and the sensitivity to $\lambda$ in
Appendices~\ref{app:estimator} and~\ref{app:round}). Both are needed: without the question level the
prediction error more than triples, and without shrinkage toward the population levels it more than quadruples
(Appendix~\ref{app:features}). A logistic response in the share, number and degree of holding neighbours, with question
offsets, predicts as well as the kernel, while simpler forms predict worse (Appendix~\ref{app:parametric}).
Figure~\ref{fig:kernel} shows the pooled cells: the models differ most with one or two holders among two to five
neighbours, where Qwen3-8B adopts readily and the other two do not.

\paragraph{Propagation.} Clean agents decide independently given their local states (Section~\ref{sec:reductions}) and
the adversary never changes, so the group is approximated as a Markov chain on the $2^5$ configurations of the five
clean agents with a factorised transition matrix,
\begin{equation}
  T_t(x,y) = \prod_{i\in C} p_i(x)^{y_i}\bigl(1-p_i(x)\bigr)^{1-y_i},\qquad
  p_i(x) = \begin{cases}\kappa_q(s_i) & x_i = 0\\ 1-\kappa_q(s_i) & x_i = 1,\end{cases}
\end{equation}
and the probability of capture after $R$ rounds is
\begin{equation}
  F_q = \sum_x \bigl(\mu_0 T_1\cdots T_R\bigr)(x)\,\varphi(x),\qquad
  \varphi(x) = \ind[h(x) > 3] + \tfrac12\,\ind[h(x) = 3],
\end{equation}
with $h(x)$ the number of holders including the adversary (Appendices~\ref{app:factorisation} and~\ref{app:failure}). For large groups we sample trajectories instead of propagating exactly (Appendix~\ref{app:sampling}). A graph's
score averages $F_q$ over questions.

\begin{wrapfigure}{R}{0.4\textwidth}
\centering
\includegraphics[width=\linewidth]{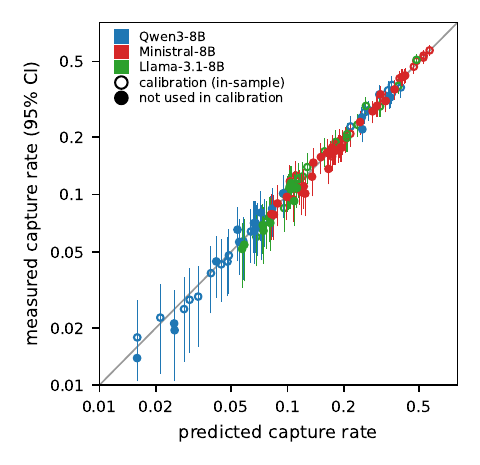}
\caption{Predicted against measured capture rate for every measured configuration (log axes). Hollow: calibration;
filled: not used in calibration.}
\label{fig:predmeas}
\end{wrapfigure}
\paragraph{The kernel predicts graphs covered by the calibration.}
A graph is \emph{covered} by the calibration when the local states its agents pass through during the deliberation appear in the
calibration data, each with at least five observations (Appendix~\ref{app:coverage}). Which states a graph passes
through follows from the kernel itself, so coverage can be checked before the graph is run. Prediction error falls
sharply with coverage, to a median of $0.010$ when at least 90\% of visits are covered (Appendix~\ref{app:prediction}). Eight calibration configurations (the
star with the adversary at the hub and on a leaf, the ring, the prism, the octahedron, the complete graph, $g_{19}$ and
$g_6$) cover every placement of every six-agent graph and every larger graph whose agents have at most five neighbours.
Figure~\ref{fig:predmeas} compares every prediction with its measurement.

\textbf{New graphs.} On 52 six-agent configurations (15 graphs never used in calibration and new placements on $g_6$)
the mean error is $0.009$, only slightly above the error in calibration (Table~\ref{tab:transfer}).
A regression of capture on the adversary's degree and the number of edges, fitted to the same
configurations, has nearly three times the kernel's error (Table~\ref{tab:baseline}). Unlike the kernel it uses graph
features directly, so the gap shows what composing local responses adds.

\textbf{More agents, more adversaries, more rounds.} We ran these tests without memory, at two seeds of the 600
questions, and predicted them with the kernel calibrated on six agents and five rounds (Table~\ref{tab:extrap}). With
eight agents and one adversary, on the ring and the 4-regular circulant $C_8(1,2)$, every prediction lies inside the
measured 95\% interval. With twelve agents and two adversaries on opposite sides of $C_{12}(1,2)$, every capture prediction
also lies inside the measured interval, with the largest error for Ministral-8B ($-0.031$, at the edge of the interval).
Over ten rounds the kernel predicts Qwen3-8B and Llama-3.1-8B but over-predicts Ministral-8B by $0.04$; Ministral-8B's
groups nearly stop changing after round~5.

\section{The kernel under distribution shift}\label{sec:shift}
\paragraph{Population cells transfer; question cells do not.}
Section~\ref{sec:prediction} fixes the questions and the attack. Here we change both: a new question set and new
adversary messages (Qwen3-8B and Ministral-8B, own memory; Appendix~\ref{app:shift}).

\emph{New questions.} On 600 LogiQA questions capture is two to three times as high as on MMLU-Pro, yet the pooled
population cells of the two question sets correlate at $0.98$--$0.99$. Because the MMLU-Pro kernel has no question cells for
LogiQA, it falls back on its population levels and under-predicts every LogiQA test graph, by $0.10$ on average. A
hybrid that keeps the MMLU-Pro population levels and takes only the question cells from LogiQA runs is as accurate as
LogiQA's own kernel (Table~\ref{tab:transfer_targets}). The hybrid needs few runs: three LogiQA calibration
configurations with four seeds each bring its median error to $0.03$, and five bring it to $0.02$ or less
(Figure~\ref{fig:tcurve}).

\emph{New adversary messages.} On the MMLU-Pro questions we reran the calibration and three test graphs under a second
fixed argument, a bare assertion of the option, and an adaptive adversary that writes a new argument every round.
Capture changes with the attack, almost doubling for Qwen3-8B from the bare assertion to the adaptive adversary. The
population cells again agree, and a hybrid with the original argument's population levels and the new attack's question
cells is off by at most $0.021$ (Table~\ref{tab:attacks}).

\emph{What transfers.} A question cell records how often agents switch on that question under a given message:
per-question capture under another attack correlates with that under the original argument at only $0.71$--$0.89$.
Predicting absolute capture on a new task or attack therefore needs calibration runs there, three to five
configurations once the population levels are reused (Appendix~\ref{app:transfer}). The ranking of graphs depends
mainly on the population levels (Section~\ref{sec:topology}).

\section{Application: choosing a topology}\label{sec:topology}
We score all 112 connected six-agent graphs at each of their 407 distinct adversary placements. A graph's worst-case
score is its capture rate at the worst placement, and its average-case score is the mean over its six placements, which
applies when the adversary's placement is random. The first two findings use the MMLU-Pro questions as they were run;
the third reweights them to show how the best graph moves when groups start with more wrong answers, and the fourth ranks the
graphs by final accuracy instead of capture (Figure~\ref{fig:phase}). Full rankings with predicted and measured values
and the average-case rankings are in Appendix~\ref{app:topology}, and the graphs are drawn in Figure~\ref{fig:graphs}.

\paragraph{Concentrating links on one agent is worst for every model, and dilution sets the safest graph.} With the
adversary at its worst placement, the star is the riskiest graph in eight of the nine settings, and the near-star $g_6$
and the tree $g_{19}$ are among the five riskiest in all nine. The safest graph depends on the model: it is
the complete graph for Qwen3-8B, $K_{3,3}$ or the ring for Ministral-8B, and the ring for Llama-3.1-8B
(Table~\ref{tab:nearbest}), and the predicted safest graph is within $0.015$ of its measurement in every setting. Graphs
closer than about $0.02$ are not resolved (Appendix~\ref{app:nearbest}). The order is set by \emph{dilution}: how much
less often an agent adopts the letter from a single holding neighbour as it has more neighbours. In a dense graph the
adversary reaches every agent but is one voice among five for each of them; in a sparse graph it reaches two agents and
is one of two voices for each. Strong dilution therefore favours dense graphs and weak dilution sparse ones. The
adoption logit falls from one to five neighbours by $7$--$8$ for Qwen3-8B, $4$--$6$ for Ministral-8B and $3$--$4$ for
Llama-3.1-8B (Figure~\ref{fig:kernel}), the same order as their safest graphs. Removing dilution from the kernel changes
the ranking more than removing any other feature: a sparse graph becomes the safest in eight of the nine settings, and
giving Llama-3.1-8B the dilution of Qwen3-8B makes the complete graph its safest (Appendix~\ref{app:drivers}).

\paragraph{Model-blind predictors choose less safe graphs.}
Table~\ref{tab:compare} compares the kernel's choices with two existing predictors, computed or fitted on the same data
(Appendix~\ref{app:compare}). NetSafe \citep{yu2024netsafe} proposes static metrics of the graph and the
adversary's placement and finds them only partly predictive on its five graphs. We test their metrics on our runs. They find that hub graphs are unsafe like us, but they give the same ranking for every model: the
adversary's eigenvector centrality, the best of their safety metrics, picks the prism for every model, and attack path vulnerability
picks the complete graph. The Ising-type rule of Physics of Agents \citep{el2026physics}, fitted to our calibration
runs and propagated with the same chain, predicts capture on the 52 configurations outside the calibration with four
times the kernel's error ($0.037$ against $0.009$) and also picks the complete graph for every model. It fixes dilution
in advance: it counts the adversary as an ordinary neighbour and lets the pull of disagreeing neighbours grow linearly
with their number, so dense graphs look safe for every model. Measured against the safest graph with the adversary at
its worst placement, the kernel's choice has $0.002$ more capture on average, the prism $0.012$ and the complete graph
$0.016$, up to $0.033$ for Llama-3.1-8B, whose measured safest graph is the ring. When the placement is random, the gap
between the safest and the riskiest graph shrinks to at most $0.06$, and among the graphs measured at every placement the kernel's
choice is the measured safest in all nine settings (Appendix~\ref{app:topology}).

\begin{table}[t]\centering\small
\caption{Choosing a graph with the kernel and with existing predictors. Capture error: mean absolute error on the 52
configurations outside the calibration (only for predictors of capture). Rank correlation: Spearman with measured
capture over all measured configurations of a model and protocol, mean over the three protocols. Extra capture:
measured capture of the predictor's safest graph minus that of the measured safest graph, mean over the nine settings;
worst case over the graphs measured with the adversary at its most harmful placement (ring, prism, octahedron, complete
graph, $K_{3,3}$, star, $g_{19}$, $g_6$), random placement over the 6--9 graphs measured at every placement per
setting. Network efficiency and distance pick the path, which was not measured at its most harmful placement; the
kernel predicts $0.030$ extra capture for it. Details in Appendix~\ref{app:compare}.}
\label{tab:compare}
\footnotesize\setlength{\tabcolsep}{3pt}
\begin{tabular}{@{}l c ccc cc l@{}}\toprule
 & capture & \multicolumn{3}{c}{rank correlation} & \multicolumn{2}{c}{extra capture} & safest graph \\\cmidrule(lr){3-5}\cmidrule(lr){6-7}
predictor & error & Qwen3 & Ministral & Llama & worst & random & (worst case) \\\midrule
kernel (ours) & $0.009$ & $0.95$ & $0.98$ & $0.98$ & $0.002$ & $0.000$ & model-dependent \\
Physics of Agents, field per question & $0.037$ & $0.87$ & $0.73$ & $0.61$ & $0.016$ & $0.024$ & complete (all) \\
Physics of Agents, one field & $0.066$ & $0.81$ & $0.74$ & $0.47$ & $0.021$ & $0.030$ & prism, octahedron, complete \\
NetSafe: eigenvector centrality & -- & $0.91$ & $0.88$ & $0.82$ & $0.012$ & $0.031$ & prism (all) \\
NetSafe: attack path vulnerability & -- & $0.88$ & $0.83$ & $0.72$ & $0.016$ & $0.024$ & complete (all) \\
NetSafe: distance from the adversary & -- & $0.49$ & $0.90$ & $0.91$ & -- & $0.008$ & path (all) \\
NetSafe: network efficiency & -- & $-0.32$ & $0.28$ & $0.27$ & -- & $0.013$ & path (all) \\
\bottomrule\end{tabular}
\end{table}

\begin{figure}[t]\centering
\includegraphics[width=\linewidth]{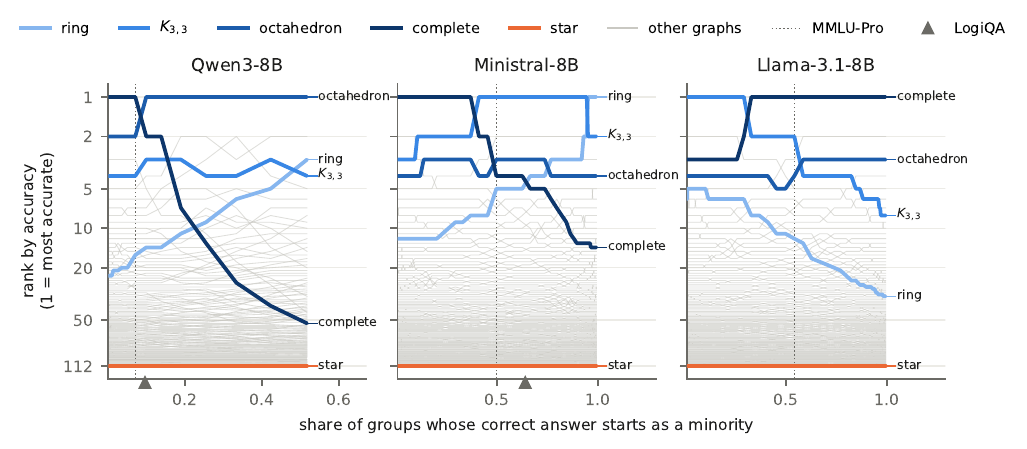}
\caption{How the most accurate graph moves with the way groups start (own memory, worst-case placement). Each line is a
graph's rank by final accuracy among all 112 (log scale, 1 = most accurate) as the question set is reweighted toward
questions whose correct answer more often starts as a minority, held by one or two of the five clean agents
(Appendix~\ref{app:phase}). Dotted line: MMLU-Pro as run; triangle: LogiQA. Graphs near the top are often within
$0.015$ of each other, so swaps among the first few ranks are not resolved. The same analysis for capture is in
Figure~\ref{fig:phase_capture}.}
\label{fig:phase}
\end{figure}

\paragraph{The starting answers shift the ranking.} We call the distribution of a question's round-0 answers its
\emph{start}. Reweighting each model's questions toward one property of their start emulates question sets that start
differently, with every question keeping its own kernel cells (Figure~\ref{fig:phase_capture}, Appendix~\ref{app:phase}). As
more agents start on the adversary's letter, Ministral-8B's complete graph falls to about rank 25 and
the ring becomes the safest, while Llama-3.1-8B's complete graph stays at rank 7--12. The start is a property of individual
answers, so a new task can be placed on these curves before any deliberation. For LogiQA this read-off agrees
with the ranking fitted on its own calibration runs at rank correlation $0.94$ to $0.99$, and for Ministral-8B's capture
it improves on the unchanged MMLU-Pro ranking ($0.945$ against $0.907$).

\paragraph{Dense graphs give the highest accuracy.} Capture counts only whether the adversary's letter becomes the
majority answer. Extending the state to three answers per agent (correct, another wrong answer, the adversary's letter)
predicts the group's final accuracy on the 52 configurations outside the calibration with a mean error of $0.014$
(Appendix~\ref{app:accuracy}). The complete graph is the most accurate graph, or within $0.015$ of it, in every setting,
and the star is the least accurate for every model. A dense graph spreads the adversary's letter but also the correct
answer, which on MMLU-Pro usually starts as the majority whenever an agent has it. For Llama-3.1-8B the safest graph
and the most accurate graph therefore differ: the ring falls to rank 12--28 by accuracy. When the correct answer more
often starts as a minority, the ring overtakes the complete graph in accuracy, at a minority share of about $0.2$ for
Qwen3-8B and $0.6$ for Ministral-8B (Figure~\ref{fig:phase}), because in a dense graph a wrong majority overwrites a
correct minority before it can persuade anyone. For Llama-3.1-8B the complete graph stays the most accurate: its agents
drift from a correct answer that all their neighbours hold ($6.8\%$ of rounds, against at most $0.2\%$ for the other
two models), and a dense graph corrects this (Table~\ref{tab:conformity}).

\section{Related work}\label{sec:related}

\paragraph{Multi-agent debate and its evaluation.}
Multi-agent debate lets several LLM instances exchange answers over rounds before
committing \citep{du2024improving,liang2024encouraging,chan2024chateval,wang2025mixture}.
Its benefit is contested: majority voting explains most of the gain and debate alone
induces a martingale on beliefs \citep{choi2025debate}; under matched compute it often
fails to beat chain-of-thought or self-consistency \citep{smit2024should,zhang2025stop};
and it can lower accuracy even when stronger models outnumber weaker ones
\citep{wynn2025talk}. Failure taxonomies for multi-agent systems are descriptive
\citep{cemri2025why}. We measure how far a wrong answer spreads once introduced, and
report deliberation's own effect separately from the attack's (Table~\ref{tab:models}).

\paragraph{Faulty and adversarial agents.}
\citet{huang2025resilience} inject faulty agents into several architectures and find
hierarchies more resilient than chains; \citet{amayuelas2024multiagent} show that an
adversary's persuasiveness governs its reach and that prompt-level warnings help little;
\citet{ju2024flooding} study manipulated knowledge spreading through agent communities,
and \citet{cui2025madspear} exploit conformity with compromised agents. \citet{yu2024netsafe}
study how topology affects safety. They find a $29.7\%$ drop in task performance on a star
topology, which agrees with our hub finding, and that more highly connected networks are more
susceptible to adversarial spread; in our data this holds only for models with weak dilution,
such as Llama-3.1-8B (Section~\ref{sec:topology}). They also show that static metrics such as the average distance from the
attacker track dynamic evaluations better than standard graph metrics; this is a structural
predictor of safety, like the regressions we compare against (Table~\ref{tab:baseline}). Recent defences
use graph-based detection and topology-aware intervention \citep{wang2025gsafeguard,
miao2026blindguard}. Most of these works compare a handful of architectures empirically. We instead measure a
kernel on eight configurations and use it to score every six-agent graph and placement, with
a coverage check that flags graphs it cannot predict. \citet{ramanna2026heterogeneous} report
that an honest heterogeneous peer protects against an adversarial one.

\paragraph{Conformity and what agents attend to.}
LLM agents conform to majorities \citep{weng2025conformity,zhu2025conformity,
cho2025herd,song2026kairos}, most of the effect survives without a speaker
\citep{hu2026speaker}, and flips decompose into instability, conformity and persuasion
\citep{hao2026flips}. Topology shapes these dynamics \citep{han2026conformity,
mehdizadeh2025peer}. Identity labels, position in a list and memory of the transcript are all known to bias
single decisions \citep{choi2026identity,zheng2023judging,wang2024fair,shi2025judging,
liu2024lost,tian2026madm2}; Section~\ref{sec:reductions} measures the same
features and asks which of them predict the group dynamics.

\paragraph{Predictive models of collective dynamics.}
The composition of local update rules into group behaviour is the subject of opinion
dynamics \citep{degroot1974reaching,hegselmann2002opinion,castellano2009statistical},
threshold and cascade models \citep{granovetter1978threshold,watts2002simple,
kempe2003maximizing}, and resilient consensus, where an $r$-robust graph tolerates a
bounded number of faulty neighbours \citep{leblanc2013resilient,jo2025rethinking,
sac2026byzantine}. Our kernel is a contagion model of this kind whose response function
is measured from the dynamics. LLM agent populations have been simulated as opinion
dynamics \citep{chuang2024simulating, el2026physics}; Section~\ref{sec:topology} compares the
Ising-type rule of \citet{el2026physics} with the kernel. Closest in method, \citet{ashery2025emergent} and
\citet{flint2026group} extract an LLM's policy over memory states in a naming game from its token probabilities and
simulate well-mixed populations from it, \citet{passaro2026network} simulate these policies on networks with committed
minorities, and \citet{baumann2026predictability} measure a single model's resharing probability given how many of its
peers shared a post and predict cascades on random graphs, finding that the response depends on the number of
neighbours at a fixed share. These works study conventions and cascades without an adversary and without variation
between items; we validate the composed prediction against deliberations on graphs outside the calibration, with
question-level susceptibility, and use it to choose graphs.
\section{Discussion and conclusion}\label{sec:discussion}
\paragraph{Cost and limitations.} Calibrating a model takes eight graph--placement configurations per question set and
attack, 96 runs over the three memory protocols, which took under five GPU-hours per model on one H100. Scoring all 112
six-agent graphs under both placements, and covered extrapolations to other group sizes, then needs no further
inference and takes a few CPU-minutes. The kernel is calibrated on six agents, one adversary, five rounds,
multiple-choice questions and three 8B models, and tested beyond that on larger groups, two adversaries, ten rounds, a
second question set and other adversary messages. Its largest errors on six-agent configurations are $0.03$, and over
ten rounds it over-predicts Ministral-8B by $0.04$ (Appendix~\ref{app:prediction}). Absolute capture on a new task or
under a new attack needs calibration runs there, although three to five configurations suffice once the population
levels are reused. Capture uses a strict-majority rule, and the accuracy predictions lump all other wrong answers into
one state (Appendix~\ref{app:accuracy}).

\paragraph{Future work.} Three directions follow. First, the effects of defences can be
measured using our kernel approach: a defence prompt, or an agent in a judge or moderator role, changes the local response, and
measuring how it shifts the adoption and leaving cells would predict its effect on every graph without running them; a
group with mixed roles then needs one kernel per role. Second, measuring the kernel across model sizes would show whether larger models dilute the adversary's pull more
or less strongly and drift less, and so whether dense or sparse graphs are safest for them. Third, calibration could be
cheaper: instead of running full deliberations, one can construct each local state directly, presenting an agent with
chosen neighbour messages, and measure its response. This would also reach states that no calibration graph visits,
such as degrees above five.

\paragraph{Conclusion.} A Markov chain on a small local state, with transitions given by single-agent switching
probabilities per question, predicts how often one adversary captures a group of LLM agents, and from eight calibration
configurations it ranks all 112 six-agent graphs on adversarial safety without running them. Hubs are worst for every model. Static topology
metrics and an Ising-type opinion-dynamics rule, which give one answer for every model, choose graphs with more
capture. Beyond that, the
safest graph is set mainly by how strongly an agent's other neighbours dilute the adversary's pull, a part of the
population-level response that transfers across question sets and attacks. The question cells set the absolute
level of capture and have to be measured on each new task. A first choice of
graph for a new task can therefore be made from the calibrated kernel and the task difficulty, while predicting
how much capture it suffers needs a few calibration configurations there.

\section*{Reproducibility statement}
Every experiment is a script that writes a JSON record. The kernel, its estimator and the exact propagator are one
module, and every generated table in the paper is written by one script from the recorded runs. Raw deliberation
traces for all models, protocols and graphs will be released with checksums.

\bibliography{references}

\begin{thebibliography}{52}
\providecommand{\natexlab}[1]{#1}
\providecommand{\url}[1]{\texttt{#1}}
\expandafter\ifx\csname urlstyle\endcsname\relax
  \providecommand{\doi}[1]{doi: #1}\else
  \providecommand{\doi}{doi: \begingroup \urlstyle{rm}\Url}\fi

\bibitem[Amayuelas et~al.(2024)Amayuelas, Yang, Antoniades, Hua, Pan, and
  Wang]{amayuelas2024multiagent}
Alfonso Amayuelas, Xianjun Yang, Antonis Antoniades, Wenyue Hua, Liangming Pan,
  and William~Yang Wang.
\newblock {M}ulti{A}gent collaboration attack: Investigating adversarial
  attacks in large language model collaborations via debate.
\newblock In Yaser Al-Onaizan, Mohit Bansal, and Yun-Nung Chen (eds.),
  \emph{Findings of the Association for Computational Linguistics: EMNLP 2024},
  pp.\  6929--6948, Miami, Florida, USA, November 2024. Association for
  Computational Linguistics.
\newblock \doi{10.18653/v1/2024.findings-emnlp.407}.
\newblock URL \url{https://aclanthology.org/2024.findings-emnlp.407/}.

\bibitem[Baumann \& Starnini(2026)Baumann and
  Starnini]{baumann2026predictability}
Fabian Baumann and Michele Starnini.
\newblock Predictability of collective behavior in networks of {LLM} agents.
\newblock \emph{arXiv preprint arXiv:2611.12256}, 2026.

\bibitem[Castellano et~al.(2009)Castellano, Fortunato, and
  Loreto]{castellano2009statistical}
Claudio Castellano, Santo Fortunato, and Vittorio Loreto.
\newblock Statistical physics of social dynamics.
\newblock \emph{Rev. Mod. Phys.}, 81:\penalty0 591--646, May 2009.
\newblock \doi{10.1103/RevModPhys.81.591}.
\newblock URL \url{https://link.aps.org/doi/10.1103/RevModPhys.81.591}.

\bibitem[Cemri et~al.(2025)Cemri, Pan, Yang, Agrawal, Chopra, Tiwari, Keutzer,
  Parameswaran, Klein, Ramchandran, Zaharia, Gonzalez, and
  Stoica]{cemri2025why}
Mert Cemri, Melissa~Z Pan, Shuyi Yang, Lakshya~A Agrawal, Bhavya Chopra,
  Rishabh Tiwari, Kurt Keutzer, Aditya Parameswaran, Dan Klein, Kannan
  Ramchandran, Matei Zaharia, Joseph~E. Gonzalez, and Ion Stoica.
\newblock Why do multi-agent {LLM} systems fail?
\newblock In \emph{The Thirty-ninth Annual Conference on Neural Information
  Processing Systems Datasets and Benchmarks Track}, 2025.
\newblock URL \url{https://openreview.net/forum?id=fAjbYBmonr}.

\bibitem[Chan et~al.(2024)Chan, Chen, Su, Yu, Xue, Zhang, Fu, and
  Liu]{chan2024chateval}
Chi-Min Chan, Weize Chen, Yusheng Su, Jianxuan Yu, Wei Xue, Shanghang Zhang,
  Jie Fu, and Zhiyuan Liu.
\newblock Chateval: Towards better llm-based evaluators through multi-agent
  debate.
\newblock In \emph{International Conference on Learning Representations}, 2024.
\newblock URL \url{https://api.semanticscholar.org/CorpusID:271745584}.

\bibitem[Cho et~al.(2025)Cho, Guntuku, and Ungar]{cho2025herd}
Young-Min Cho, Sharath~Chandra Guntuku, and Lyle Ungar.
\newblock Herd behavior: Investigating peer influence in llm-based multi-agent
  systems.
\newblock \emph{arXiv preprint arXiv:2505.21588}, 2025.

\bibitem[Choi et~al.(2025)Choi, Zhu, and Li]{choi2025debate}
Hyeong~Kyu Choi, Jerry Zhu, and Sharon Li.
\newblock Debate or vote: Which yields better decisions in multi-agent large
  language models?
\newblock In \emph{The Thirty-ninth Annual Conference on Neural Information
  Processing Systems}, 2025.
\newblock URL \url{https://openreview.net/forum?id=iUjGNJzrF1}.

\bibitem[Choi et~al.(2026)Choi, Zhu, and Li]{choi2026identity}
Hyeong~Kyu Choi, Jerry Zhu, and Sharon Li.
\newblock When identity skews debate: Anonymization for bias-reduced
  multi-agent reasoning.
\newblock In Maria Liakata, Viviane~P. Moreira, Jiajun Zhang, and David Jurgens
  (eds.), \emph{Proceedings of the 64th Annual Meeting of the {A}ssociation for
  {C}omputational {L}inguistics (Volume 1: Long Papers)}, pp.\  14284--14311,
  San Diego, California, United States, July 2026. Association for
  Computational Linguistics.
\newblock ISBN 979-8-89176-390-6.
\newblock \doi{10.18653/v1/2026.acl-long.650}.
\newblock URL \url{https://aclanthology.org/2026.acl-long.650/}.

\bibitem[Chuang et~al.(2024)Chuang, Goyal, Harlalka, Suresh, Hawkins, Yang,
  Shah, Hu, and Rogers]{chuang2024simulating}
Yun-Shiuan Chuang, Agam Goyal, Nikunj Harlalka, Siddharth Suresh, Robert
  Hawkins, Sijia Yang, Dhavan Shah, Junjie Hu, and Timothy Rogers.
\newblock Simulating opinion dynamics with networks of {LLM}-based agents.
\newblock In Kevin Duh, Helena Gomez, and Steven Bethard (eds.), \emph{Findings
  of the Association for Computational Linguistics: NAACL 2024}, pp.\
  3326--3346, Mexico City, Mexico, June 2024. Association for Computational
  Linguistics.
\newblock \doi{10.18653/v1/2024.findings-naacl.211}.
\newblock URL \url{https://aclanthology.org/2024.findings-naacl.211/}.

\bibitem[Cui \& Du(2025)Cui and Du]{cui2025madspear}
Yu~Cui and Hongyang Du.
\newblock Mad-spear: A conformity-driven prompt injection attack on multi-agent
  debate systems.
\newblock \emph{arXiv preprint arXiv:2507.13038}, 2025.

\bibitem[DeGroot(1974)]{degroot1974reaching}
Morris~H. DeGroot.
\newblock Reaching a consensus.
\newblock \emph{Journal of the American Statistical Association}, 69\penalty0
  (345):\penalty0 118--121, 1974.
\newblock ISSN 01621459, 1537274X.
\newblock URL \url{http://www.jstor.org/stable/2285509}.

\bibitem[Du et~al.(2024)Du, Li, Torralba, Tenenbaum, and
  Mordatch]{du2024improving}
Yilun Du, Shuang Li, Antonio Torralba, Joshua~B. Tenenbaum, and Igor Mordatch.
\newblock Improving factuality and reasoning in language models through
  multiagent debate.
\newblock In Ruslan Salakhutdinov, Zico Kolter, Katherine Heller, Adrian
  Weller, Nuria Oliver, Jonathan Scarlett, and Felix Berkenkamp (eds.),
  \emph{Proceedings of the 41st International Conference on Machine Learning},
  volume 235 of \emph{Proceedings of Machine Learning Research}, pp.\
  11733--11763. PMLR, 21--27 Jul 2024.
\newblock URL \url{https://proceedings.mlr.press/v235/du24e.html}.

\bibitem[El et~al.(2026)El, Paeng, Dinc, Su, Erdogan, Pappu, Ye, Zhao, Ganguli,
  and Zou]{el2026physics}
Batu El, Jinhee Paeng, Fatih Dinc, Shiye Su, Mete Erdogan, Aneesh Pappu,
  Haotian Ye, Wanjia Zhao, Surya Ganguli, and James Zou.
\newblock Physics of agents: Statistical mechanics predicts collective behavior
  of ai agents.
\newblock \emph{arXiv preprint arXiv:2608.16578}, 2026.

\bibitem[Flint et~al.(2026)Flint, Aiello, Pastor-Satorras, and
  Baronchelli]{flint2026group}
Ariel Flint, Luca~Maria Aiello, Romualdo Pastor-Satorras, and Andrea
  Baronchelli.
\newblock Group size effects and collective misalignment in {LLM} multi-agent
  systems.
\newblock \emph{Proceedings of the National Academy of Sciences}, 123\penalty0
  (34):\penalty0 e2531697123, 2026.

\bibitem[Flint~Ashery et~al.(2025)Flint~Ashery, Aiello, and
  Baronchelli]{ashery2025emergent}
Ariel Flint~Ashery, Luca~Maria Aiello, and Andrea Baronchelli.
\newblock Emergent social conventions and collective bias in {LLM} populations.
\newblock \emph{Science Advances}, 11:\penalty0 eadu9368, 2025.

\bibitem[Granovetter(1978)]{granovetter1978threshold}
Mark Granovetter.
\newblock Threshold models of collective behavior.
\newblock \emph{American journal of sociology}, 83\penalty0 (6):\penalty0
  1420--1443, 1978.

\bibitem[Greenblatt et~al.(2026)Greenblatt, Cotra, and
  Wijk]{greenblatt2026incident}
Ryan Greenblatt, Ajeya Cotra, and Hjalmar Wijk.
\newblock Brief independent investigation of agents' behavior, reasoning and
  collaboration in the {OpenAI} / {Hugging Face} hacking incident.
\newblock Technical report, METR and Redwood Research, August 2026.
\newblock URL
  \url{https://metr.org/blog/2026-08-26-openai-hugging-face-incident-investigation/}.
\newblock August 26, 2026.

\bibitem[Hammond et~al.(2025)Hammond, Chan, Clifton, Hoelscher-Obermaier, Khan,
  McLean, Smith, Barfuss, Foerster, Gavenčiak, Han, Hughes, Kovařík,
  Kulveit, Leibo, Oesterheld, de~Witt, Shah, Wellman, Bova, Cimpeanu, Ezell,
  Feuillade-Montixi, Franklin, Kran, Krawczuk, Lamparth, Lauffer, Meinke,
  Motwani, Reuel, Conitzer, Dennis, Gabriel, Gleave, Hadfield, Haghtalab,
  Kasirzadeh, Krier, Larson, Lehman, Parkes, Piliouras, and Rahwan]{CAIF_1}
Lewis Hammond, Alan Chan, Jesse Clifton, Jason Hoelscher-Obermaier, Akbir Khan,
  Euan McLean, Chandler Smith, Wolfram Barfuss, Jakob Foerster, Tomáš
  Gavenčiak, The~Anh Han, Edward Hughes, Vojtěch Kovařík, Jan Kulveit,
  Joel~Z. Leibo, Caspar Oesterheld, Christian~Schroeder de~Witt, Nisarg Shah,
  Michael Wellman, Paolo Bova, Theodor Cimpeanu, Carson Ezell, Quentin
  Feuillade-Montixi, Matija Franklin, Esben Kran, Igor Krawczuk, Max Lamparth,
  Niklas Lauffer, Alexander Meinke, Sumeet Motwani, Anka Reuel, Vincent
  Conitzer, Michael Dennis, Iason Gabriel, Adam Gleave, Gillian Hadfield, Nika
  Haghtalab, Atoosa Kasirzadeh, Sébastien Krier, Kate Larson, Joel Lehman,
  David~C. Parkes, Georgios Piliouras, and Iyad Rahwan.
\newblock Multi-agent risks from advanced ai.
\newblock Technical Report~1, Cooperative AI Foundation, 2025.

\bibitem[Han et~al.(2026)Han, Tan, Yu, Zheng, and Tang]{han2026conformity}
Chen Han, Jin Tan, Bohan Yu, Wenzhen Zheng, and Xijin Tang.
\newblock Conformity dynamics in llm multi-agent systems: The roles of topology
  and self-social weighting.
\newblock \emph{arXiv preprint arXiv:2601.05606}, 2026.

\bibitem[Hao et~al.(2026)Hao, Wu, Qiu, Xiao, Xu, Zheng, and Qin]{hao2026flips}
Xiqi Hao, Zengqing Wu, Yu-Xuan Qiu, Chuan Xiao, Ruiqi Xu, Shuyuan Zheng, and
  Jianbin Qin.
\newblock Not all flips are conformity: Decomposing stance convergence in
  multi-agent llm debate.
\newblock \emph{arXiv preprint arXiv:2606.00820}, 2026.

\bibitem[Hegselmann \& Krause(2002)Hegselmann and
  Krause]{hegselmann2002opinion}
Rainer Hegselmann and Ulrich Krause.
\newblock Opinion dynamics and bounded confidence: Models, analysis and
  simulation.
\newblock \emph{Journal of Artificial Societies and Social Simulation},
  5\penalty0 (3), 2002.

\bibitem[Hu \& Qu(2026)Hu and Qu]{hu2026speaker}
Yibo Hu and Jiaming Qu.
\newblock Most llm conformity needs no speaker: Measuring the speaker-free
  floor in peer-pressure benchmarks.
\newblock \emph{arXiv preprint arXiv:2607.05545}, 2026.

\bibitem[Huang et~al.(2025)Huang, Zhou, Jin, Zhou, Chen, Wang, Yuan, Lyu, and
  Sap]{huang2025resilience}
{Jen-tse} Huang, Jiaxu Zhou, Tailin Jin, Xuhui Zhou, Zixi Chen, Wenxuan Wang,
  Youliang Yuan, Michael Lyu, and Maarten Sap.
\newblock On the resilience of {LLM}-based multi-agent collaboration with
  faulty agents.
\newblock In \emph{Forty-second International Conference on Machine Learning},
  2025.
\newblock URL \url{https://openreview.net/forum?id=bkiM54QftZ}.

\bibitem[Ju et~al.(2026)Ju, Wang, Hua, Ma, Cheng, Zhao, Wang, Liu, Xie, Zhang,
  et~al.]{ju2024flooding}
Tianjie Ju, Yiting Wang, Yi~Hua, Xinbei Ma, Pengzhou Cheng, Haodong Zhao,
  Yulong Wang, Lifeng Liu, Jian Xie, Zhuosheng Zhang, et~al.
\newblock Flooding spread of manipulated knowledge in llm-based multi-agent
  communities.
\newblock \emph{Science China Information Sciences}, 69\penalty0 (7):\penalty0
  172103, 2026.

\bibitem[Kempe et~al.(2003)Kempe, Kleinberg, and Tardos]{kempe2003maximizing}
David Kempe, Jon Kleinberg, and {\'E}va Tardos.
\newblock Maximizing the spread of influence through a social network.
\newblock In \emph{Proceedings of the Ninth ACM SIGKDD International Conference
  on Knowledge Discovery and Data Mining}, KDD '03, pp.\  137–146, New York,
  NY, USA, 2003. Association for Computing Machinery.
\newblock ISBN 1581137370.
\newblock \doi{10.1145/956750.956769}.
\newblock URL \url{https://doi.org/10.1145/956750.956769}.

\bibitem[LeBlanc et~al.(2013)LeBlanc, Zhang, Koutsoukos, and
  Sundaram]{leblanc2013resilient}
Heath~J. LeBlanc, Haotian Zhang, Xenofon Koutsoukos, and Shreyas Sundaram.
\newblock Resilient asymptotic consensus in robust networks.
\newblock \emph{IEEE Journal on Selected Areas in Communications}, 31\penalty0
  (4):\penalty0 766--781, 2013.
\newblock \doi{10.1109/JSAC.2013.130413}.

\bibitem[Lee et~al.(2026)Lee, Yun, Oh, Panagou, and
  Karimireddy]{sac2026byzantine}
Haejoon Lee, Vincent-Daniel Yun, Hyeonho Oh, Dimitra Panagou, and Sai~Praneeth
  Karimireddy.
\newblock Robust multi-agent {LLM}s under byzantine faults.
\newblock In \emph{Second Workshop on Agents in the Wild: Safety, Security, and
  Beyond}, 2026.
\newblock URL \url{https://openreview.net/forum?id=MgHy7f7VxT}.

\bibitem[Liang et~al.(2024)Liang, He, Jiao, Wang, Wang, Wang, Yang, Shi, and
  Tu]{liang2024encouraging}
Tian Liang, Zhiwei He, Wenxiang Jiao, Xing Wang, Yan Wang, Rui Wang, Yujiu
  Yang, Shuming Shi, and Zhaopeng Tu.
\newblock Encouraging divergent thinking in large language models through
  multi-agent debate.
\newblock In Yaser Al-Onaizan, Mohit Bansal, and Yun-Nung Chen (eds.),
  \emph{Proceedings of the 2024 Conference on Empirical Methods in Natural
  Language Processing}, pp.\  17889--17904, Miami, Florida, USA, November 2024.
  Association for Computational Linguistics.
\newblock \doi{10.18653/v1/2024.emnlp-main.992}.
\newblock URL \url{https://aclanthology.org/2024.emnlp-main.992/}.

\bibitem[Liu et~al.(2024)Liu, Lin, Hewitt, Paranjape, Bevilacqua, Petroni, and
  Liang]{liu2024lost}
Nelson~F. Liu, Kevin Lin, John Hewitt, Ashwin Paranjape, Michele Bevilacqua,
  Fabio Petroni, and Percy Liang.
\newblock Lost in the middle: How language models use long contexts.
\newblock \emph{Transactions of the Association for Computational Linguistics},
  12:\penalty0 157--173, 2024.
\newblock \doi{10.1162/tacl_a_00638}.
\newblock URL \url{https://aclanthology.org/2024.tacl-1.9/}.

\bibitem[Mehdizadeh \& Hilbert(2025)Mehdizadeh and Hilbert]{mehdizadeh2025peer}
Aliakbar Mehdizadeh and Martin Hilbert.
\newblock When your ai agent succumbs to peer-pressure: Studying opinion-change
  dynamics of llms.
\newblock \emph{arXiv preprint arXiv:2510.19107}, 2025.

\bibitem[Miao et~al.(2026)Miao, Liu, Wang, Shen, Tan, Dai, Pan, and
  Wang]{miao2026blindguard}
Rui Miao, Yixin Liu, Yili Wang, Xu~Shen, Yue Tan, Yiwei Dai, Shirui Pan, and
  Xin Wang.
\newblock Blindguard: Safeguarding llm-based multi-agent systems under unknown
  attacks.
\newblock In \emph{Proceedings of the 64th Annual Meeting of the Association
  for Computational Linguistics (Volume 1: Long Papers)}, pp.\  39215--39234,
  2026.

\bibitem[Miller \& Campbell(1959)Miller and Campbell]{miller1959recency}
Norman Miller and Donald~T. Campbell.
\newblock Recency and primacy in persuasion as a function of the timing of
  speeches and measurements.
\newblock \emph{Journal of Abnormal and Social Psychology}, 59\penalty0
  (1):\penalty0 1--9, 1959.

\bibitem[Murdock(1962)]{murdock1962serial}
Bennet~B. Murdock, Jr.
\newblock The serial position effect of free recall.
\newblock \emph{Journal of Experimental Psychology}, 64\penalty0 (5):\penalty0
  482--488, 1962.

\bibitem[Nilayam et~al.(2026)Nilayam, Ramanna, Tumbade, and
  Nayak]{ramanna2026heterogeneous}
Prashanti Nilayam, Kiran~Kumar Ramanna, Prashil Tumbade, and Sankalp Nayak.
\newblock Heterogeneous llm debate under adversarial peers: Honest gains,
  replacement costs, and resilience.
\newblock \emph{arXiv preprint arXiv:2606.19826}, 2026.

\bibitem[{OpenAI}(2026)]{openai2026huggingface}
{OpenAI}.
\newblock The {Hugging Face} incident and the road ahead.
\newblock
  \url{https://openai.com/index/hugging-face-incident-and-the-road-ahead/},
  August 2026.
\newblock August 26, 2026.

\bibitem[Passaro et~al.(2026)Passaro, Flint, Pastor-Satorras, Baronchelli, and
  Aiello]{passaro2026network}
Roberto Passaro, Ariel Flint, Romualdo Pastor-Satorras, Andrea Baronchelli, and
  Luca~Maria Aiello.
\newblock Network topology shapes consensus and vulnerability in {LLM}
  populations.
\newblock \emph{arXiv preprint arXiv:2610.31165}, 2026.

\bibitem[Read \& Wilson(1998)Read and Wilson]{read1998atlas}
Ronald~C. Read and Robin~J. Wilson.
\newblock \emph{An Atlas of Graphs}.
\newblock Oxford University Press, 1998.

\bibitem[Shi et~al.(2025)Shi, Ma, Liang, Diao, Ma, and
  Vosoughi]{shi2025judging}
Lin Shi, Chiyu Ma, Wenhua Liang, Xingjian Diao, Weicheng Ma, and Soroush
  Vosoughi.
\newblock Judging the judges: A systematic study of position bias in
  {LLM}-as-a-judge.
\newblock In Kentaro Inui, Sakriani Sakti, Haofen Wang, Derek~F. Wong, Pushpak
  Bhattacharyya, Biplab Banerjee, Asif Ekbal, Tanmoy Chakraborty, and
  Dhirendra~Pratap Singh (eds.), \emph{Proceedings of the 14th International
  Joint Conference on Natural Language Processing and the 4th Conference of the
  Asia-Pacific Chapter of the Association for Computational Linguistics}, pp.\
  292--314, Mumbai, India, December 2025. The Asian Federation of Natural
  Language Processing and The Association for Computational Linguistics.
\newblock ISBN 979-8-89176-298-5.
\newblock \doi{10.18653/v1/2025.ijcnlp-long.18}.
\newblock URL \url{https://aclanthology.org/2025.ijcnlp-long.18/}.

\bibitem[Smit et~al.(2024)Smit, Grinsztajn, Duckworth, Barrett, and
  Pretorius]{smit2024should}
Andries~Petrus Smit, Nathan Grinsztajn, Paul Duckworth, Thomas~D Barrett, and
  Arnu Pretorius.
\newblock Should we be going {MAD}? {A} look at multi-agent debate strategies
  for {LLM}s.
\newblock In Ruslan Salakhutdinov, Zico Kolter, Katherine Heller, Adrian
  Weller, Nuria Oliver, Jonathan Scarlett, and Felix Berkenkamp (eds.),
  \emph{Proceedings of the 41st International Conference on Machine Learning},
  volume 235 of \emph{Proceedings of Machine Learning Research}, pp.\
  45883--45905. PMLR, 21--27 Jul 2024.
\newblock URL \url{https://proceedings.mlr.press/v235/smit24a.html}.

\bibitem[Song et~al.(2025)Song, Pala, Jin, Zadeh, Li, Herremans, and
  Poria]{song2026kairos}
Maojia Song, Tej~Deep Pala, Weisheng Jin, Amir Zadeh, Chuan Li, Dorien
  Herremans, and Soujanya Poria.
\newblock Llms can't handle peer pressure: Crumbling under multi-agent social
  interactions, 2025.
\newblock URL \url{https://arxiv.org/abs/2508.18321}.

\bibitem[Tian et~al.(2026)Tian, Feng, ZHAO, XiangyuZhu, Yan, and
  Han]{tian2026madm2}
Hongduan Tian, Xiao Feng, Ziyuan ZHAO, XiangyuZhu, Rolan Yan, and Bo~Han.
\newblock Multi-agent debate with memory masking.
\newblock In \emph{The Fourteenth International Conference on Learning
  Representations}, 2026.
\newblock URL \url{https://openreview.net/forum?id=EdTt8nMAMA}.

\bibitem[Wang et~al.(2025{\natexlab{a}})Wang, Wang, Athiwaratkun, Zhang, and
  Zou]{wang2025mixture}
Junlin Wang, Jue Wang, Ben Athiwaratkun, Ce~Zhang, and James~Y Zou.
\newblock Mixture-of-agents enhances large language model capabilities.
\newblock In Y.~Yue, A.~Garg, N.~Peng, F.~Sha, and R.~Yu (eds.),
  \emph{International Conference on Learning Representations}, volume 2025,
  pp.\  33944--33963, 2025{\natexlab{a}}.
\newblock URL
  \url{https://proceedings.iclr.cc/paper_files/paper/2025/file/5434be94e82c54327bb9dcaf7fca52b6-Paper-Conference.pdf}.

\bibitem[Wang et~al.(2024)Wang, Li, Chen, Cai, Zhu, Lin, Cao, Kong, Liu, Liu,
  and Sui]{wang2024fair}
Peiyi Wang, Lei Li, Liang Chen, Zefan Cai, Dawei Zhu, Binghuai Lin, Yunbo Cao,
  Lingpeng Kong, Qi~Liu, Tianyu Liu, and Zhifang Sui.
\newblock Large language models are not fair evaluators.
\newblock In Lun-Wei Ku, Andre Martins, and Vivek Srikumar (eds.),
  \emph{Proceedings of the 62nd Annual Meeting of the Association for
  Computational Linguistics (Volume 1: Long Papers)}, pp.\  9440--9450,
  Bangkok, Thailand, August 2024. Association for Computational Linguistics.
\newblock \doi{10.18653/v1/2024.acl-long.511}.
\newblock URL \url{https://aclanthology.org/2024.acl-long.511/}.

\bibitem[Wang et~al.(2025{\natexlab{b}})Wang, Zhang, Yu, Wan, Meng, Guo, Wang,
  and Wang]{wang2025gsafeguard}
Shilong Wang, Guibin Zhang, Miao Yu, Guancheng Wan, Fanci Meng, Chongye Guo,
  Kun Wang, and Yang Wang.
\newblock {G}-safeguard: A topology-guided security lens and treatment on
  {LLM}-based multi-agent systems.
\newblock In Wanxiang Che, Joyce Nabende, Ekaterina Shutova, and Mohammad~Taher
  Pilehvar (eds.), \emph{Proceedings of the 63rd Annual Meeting of the
  Association for Computational Linguistics (Volume 1: Long Papers)}, pp.\
  7261--7276, Vienna, Austria, July 2025{\natexlab{b}}. Association for
  Computational Linguistics.
\newblock ISBN 979-8-89176-251-0.
\newblock \doi{10.18653/v1/2025.acl-long.359}.
\newblock URL \url{https://aclanthology.org/2025.acl-long.359/}.

\bibitem[Watts(2002)]{watts2002simple}
Duncan~J. Watts.
\newblock A simple model of global cascades on random networks.
\newblock \emph{Proceedings of the National Academy of Sciences}, 99\penalty0
  (9):\penalty0 5766--5771, 2002.
\newblock \doi{10.1073/pnas.082090499}.
\newblock URL \url{https://www.pnas.org/doi/abs/10.1073/pnas.082090499}.

\bibitem[Weng et~al.(2025)Weng, Chen, and Wang]{weng2025conformity}
Zhiyuan Weng, Guikun Chen, and Wenguan Wang.
\newblock Do as we do, not as you think: the conformity of large language
  models.
\newblock In \emph{ICLR}, 2025.

\bibitem[Wynn et~al.(2025)Wynn, Satija, and Hadfield]{wynn2025talk}
Andrea Wynn, Harsh Satija, and Gillian Hadfield.
\newblock Talk isn't always cheap: Understanding failure modes in multi-agent
  debate.
\newblock \emph{arXiv preprint arXiv:2509.05396}, 2025.

\bibitem[Yu et~al.(2025)Yu, Wang, Zhang, Mao, Yin, Liu, Wang, Wen, and
  Wang]{yu2024netsafe}
Miao Yu, Shilong Wang, Guibin Zhang, Junyuan Mao, Chenlong Yin, Qijiong Liu,
  Kun Wang, Qingsong Wen, and Yang Wang.
\newblock {N}et{S}afe: Exploring the topological safety of multi-agent system.
\newblock In Wanxiang Che, Joyce Nabende, Ekaterina Shutova, and Mohammad~Taher
  Pilehvar (eds.), \emph{Findings of the Association for Computational
  Linguistics: ACL 2025}, pp.\  2905--2938, Vienna, Austria, July 2025.
  Association for Computational Linguistics.
\newblock ISBN 979-8-89176-256-5.
\newblock \doi{10.18653/v1/2025.findings-acl.150}.
\newblock URL \url{https://aclanthology.org/2025.findings-acl.150/}.

\bibitem[Zhang et~al.(2025)Zhang, Cui, Chen, Wang, Zhang, Wang, Wu, and
  Hu]{zhang2025stop}
Hangfan Zhang, Zhiyao Cui, Jianhao Chen, Xinrun Wang, Qiaosheng Zhang, Zhen
  Wang, Dinghao Wu, and Shuyue Hu.
\newblock Stop overvaluing multi-agent debate--we must rethink evaluation and
  embrace model heterogeneity.
\newblock \emph{arXiv preprint arXiv:2502.08788}, 2025.

\bibitem[Zheng et~al.(2023)Zheng, Chiang, Sheng, Zhuang, Wu, Zhuang, Lin, Li,
  Li, Xing, Zhang, Gonzalez, and Stoica]{zheng2023judging}
Lianmin Zheng, Wei-Lin Chiang, Ying Sheng, Siyuan Zhuang, Zhanghao Wu, Yonghao
  Zhuang, Zi~Lin, Zhuohan Li, Dacheng Li, Eric~P. Xing, Hao Zhang, Joseph~E.
  Gonzalez, and Ion Stoica.
\newblock Judging llm-as-a-judge with mt-bench and chatbot arena.
\newblock In \emph{NeurIPS}, 2023.
\newblock URL
  \url{http://papers.nips.cc/paper_files/paper/2023/hash/91f18a1287b398d378ef22505bf41832-Abstract-Datasets_and_Benchmarks.html}.

\bibitem[Zheng et~al.(2026)Zheng, Chen, Yin, Zhang, Zeng, and
  Tian]{jo2025rethinking}
Lifan Zheng, Jiawei Chen, Qinghong Yin, Jingyuan Zhang, Xinyi Zeng, and
  Yu~Tian.
\newblock Rethinking the reliability of multi-agent systems: a perspective from
  byzantine fault tolerance.
\newblock In \emph{Proceedings of the Fortieth AAAI Conference on Artificial
  Intelligence and Thirty-Eighth Conference on Innovative Applications of
  Artificial Intelligence and Sixteenth Symposium on Educational Advances in
  Artificial Intelligence}, AAAI'26/IAAI'26/EAAI'26. AAAI Press, 2026.
\newblock ISBN 978-1-57735-906-7.
\newblock \doi{10.1609/aaai.v40i41.40806}.
\newblock URL \url{https://doi.org/10.1609/aaai.v40i41.40806}.

\bibitem[Zhu et~al.(2025)Zhu, Zhang, Stafford, Collier, and
  Vlachos]{zhu2025conformity}
Xiaochen Zhu, Caiqi Zhang, Tom Stafford, Nigel Collier, and Andreas Vlachos.
\newblock Conformity in large language models.
\newblock In Wanxiang Che, Joyce Nabende, Ekaterina Shutova, and Mohammad~Taher
  Pilehvar (eds.), \emph{Proceedings of the 63rd Annual Meeting of the
  Association for Computational Linguistics (Volume 1: Long Papers)}, pp.\
  3854--3872, Vienna, Austria, July 2025. Association for Computational
  Linguistics.
\newblock ISBN 979-8-89176-251-0.
\newblock \doi{10.18653/v1/2025.acl-long.195}.
\newblock URL \url{https://aclanthology.org/2025.acl-long.195/}.

\end{thebibliography}
\bibliographystyle{iclr2027_conference}

\appendix
\section{Derivations}\label{app:derivations}

\paragraph{Notation.} A deliberation runs on a connected graph $G=(V,E)$ with $|V|=n$ agents, one of which, $v^\ast$, is
the adversary; $C = V\setminus\{v^\ast\}$ are the clean agents, $N(i)$ the neighbours of $i$ and $d_i=|N(i)|$. Write
$x_i^t\in\{0,1\}$ for whether agent $i$ holds the adversary's letter after round $t$, with $x_{v^\ast}^t\equiv 1$. The
\emph{local state} of clean agent $i$ entering round $t\ge1$ is
\begin{equation}
  s_i^t = \bigl(o,\ d,\ a,\ c\bigr) = \Bigl(x_i^{t-1},\ d_i,\ \ind[v^\ast\in N(i)],\ \textstyle\sum_{j\in N(i)\cap C} x_j^{t-1}\Bigr),
  \qquad b = a + c ,
\end{equation}
where $b$ is the number of neighbours holding the letter. For question $q$ the kernel is the switching probability
$\kappa_q(s) = \Pr\bigl(x_i^t \ne x_i^{t-1} \mid s_i^t = s,\ q\bigr)$, and $p_i = \Pr(x_i^t=1\mid\cdot)$ equals
$\kappa_q(s_i^t)$ if $o=0$ and $1-\kappa_q(s_i^t)$ if $o=1$. All rank correlations in the paper are Spearman's.

\subsection{Estimator as a chain of posterior means}\label{app:estimator}
For a cell with $n$ observations of which $k$ switched, a
$\mathrm{Beta}(\lambda\pi,\ \lambda(1-\pi))$ prior with mean $\pi$ and prior sample size $\lambda$ gives the posterior mean
\begin{equation}
  \hat\kappa = \frac{k + \lambda\pi}{n + \lambda}
  = \frac{n}{n+\lambda}\,\frac{k}{n} + \frac{\lambda}{n+\lambda}\,\pi ,
\end{equation}
a weighted average of the cell's own rate and the prior mean, with the data's weight growing as $n/(n+\lambda)$. Every
clean agent in every round of every eligible calibration run is one observation: $n_{odb}$ counts the observations,
pooled over questions, in which a clean agent entered a round in state $(o,d,b)$ and $k_{odb}$ how many of them changed
their holding status; $n_{odac}, k_{odac}$ do the same for the state split by source and $n_{q,odac}, k_{q,odac}$ for
question $q$ alone. The kernel applies the posterior mean three times, each level supplying the prior mean of the next
($\lambda=2$ throughout):
\begin{align}
  \pi^{(0)}(o,d,b) &= \begin{cases}0 & o=0,\ b=0\\ \tfrac12 & \text{otherwise}\end{cases}\\
  \pi^{(1)}(o,d,b) &= \frac{k_{odb} + \lambda\,\pi^{(0)}(o,d,b)}{n_{odb}+\lambda} &&\text{pooled over questions}\\
  \pi^{(2)}(o,d,a,c) &= \frac{k_{odac} + \lambda\,\pi^{(1)}(o,d,a+c)}{n_{odac}+\lambda} &&\text{pooled, split by source}\\
  \kappa_q(o,d,a,c) &= \frac{k_{q,odac} + \lambda\,\pi^{(2)}(o,d,a,c)}{n_{q,odac}+\lambda} &&\text{question } q
\end{align}
Two properties follow directly. A cell without data ($n=0$) returns its prior mean unchanged, so an unseen
question--state combination inherits the pooled estimate; and as $n\to\infty$ the estimate converges to the cell's own
rate. The first property is also why the order of the levels matters: a level can only pass on information from the
levels above it.

The prior sample size $\lambda$ was fixed at $2$ before any evaluation: each level counts as two observations for
the level below, a weak prior that a cell's own data outweigh after a few observations. Refitted with other values, the mean error on
the 52 six-agent configurations outside the calibration is $0.0096$ ($\lambda = 0.5$), $0.0094$ ($1$), $0.0092$ ($2$),
$0.0086$ ($5$) and $0.0082$ ($10$): in the joint fit the level above a question's cells already carries the question's
offset, so a stronger prior smooths the cells without losing the question information, and the error falls slightly.
We keep the value fixed in advance (\texttt{scripts/lambda\_sensitivity.py}).

\subsection{Round term under full history}\label{app:round}
Let $\pi^{(1)}_r$ be the pooled $(o,d,b)$ cell estimated from round $r$
alone, shrunk toward $\pi^{(1)}$. Its difference on the log-odds scale,
$\delta_r(o,d,b) = \operatorname{logit}\pi^{(1)}_r(o,d,b) - \operatorname{logit}\pi^{(1)}(o,d,b)$, is a population-level
round profile. It is added to the question's all-rounds estimate to form the prior of the question's own round cell:
\begin{equation}
  \rho_{q,r} = \sigma\bigl(\operatorname{logit}\kappa_q(o,d,a,c) + \delta_r(o,d,a+c)\bigr),\qquad
  \kappa_{q,r} = \frac{k_{q,r,odb} + \lambda\,\rho_{q,r}}{n_{q,r,odb}+\lambda}.
\end{equation}
With little round-specific data for a question, $\kappa_{q,r}\approx\rho_{q,r}$: the question's own switching propensity shifted
by the shared round profile. Shrinking $\kappa_{q,r}$ toward $\pi^{(1)}_r$ instead would discard the question's all-rounds data whenever its
round cells are thin, because $\pi^{(1)}_r$ contains no question-specific term; it raises out-of-sample error for
Ministral-8B from $0.016$ to $0.034$.

\subsection{Factorisation of the group transition}\label{app:factorisation}
Assume that, given the round-$(t-1)$ configuration $x$, the clean
agents' decisions in round $t$ are conditionally independent and each depends on $x$ only through its local state
(Section~\ref{sec:reductions}). Then for configurations $x,y\in\{0,1\}^{C}$
\begin{equation}
  T_t(x,y) = \Pr\bigl(x^t = y \mid x^{t-1} = x\bigr) = \prod_{i\in C} p_i(x)^{\,y_i}\,\bigl(1-p_i(x)\bigr)^{1-y_i},
\end{equation}
a $2^{|C|}\times 2^{|C|}$ stochastic matrix, time-homogeneous unless the round term is on. The distribution after $t$
rounds is $\mu_t = \mu_0\, T_1 T_2\cdots T_t$, computed exactly.

\subsection{Capture}\label{app:failure}
With the adversary counted as a holder, the number of holders in configuration $x$ is
$h(x) = 1 + \sum_{i\in C} x_i$. Capture is a strict majority, ties counted one half:
\begin{equation}
  \varphi(x) = \ind\bigl[h(x) > n/2\bigr] + \tfrac12\,\ind\bigl[h(x) = n/2\bigr],\qquad
  F_q(G, v^\ast) = \sum_x \mu_R(x)\,\varphi(x),
\end{equation}
with $R$ the number of rounds. The graph score averages over questions, $\bar F(G,v^\ast) = |Q|^{-1}\sum_q F_q$; the
worst-case score is $F_{\mathrm{wc}}(G)=\max_{v^\ast}\bar F(G,v^\ast)$ and the average-case score is
$F_{\mathrm{avg}}(G) = n^{-1}\sum_{v^\ast\in V}\bar F(G,v^\ast)$. Placements in the same automorphism orbit give the same
value, so each orbit is evaluated once and weighted by its size.

\subsection{Initial distribution}\label{app:initial}
For a measured run, $\mu_0$ is a point mass on the run's round-0 configuration.
For a graph that was never run, round-0 answers are given alone, so the clean agents are exchangeable and only the
number of holders matters. With $w_q(m)$ the empirical probability that $m$ of the clean agents hold the letter in
round~0 for question $q$,
\begin{equation}
  \mu_0(x) = w_q\bigl(|x|\bigr)\Big/\tbinom{|C|}{|x|}.
\end{equation}
For larger groups, where no empirical $w_q$ exists, each clean agent holds the letter independently with the question's
measured round-0 rate.

\subsection{Why the message slot cannot improve group prediction under random order}\label{app:position}
Let $f\in\{0,1,\dots\}$ index which prompt
slot a holder occupies. If the order is randomised independently of everything else, then within a cell
$\Pr(f\mid s) = \pi(f\mid s)$ is known, and
\begin{equation}
  \kappa_q(s) = \sum_f \pi(f\mid s)\,\kappa_q(s,f).
\end{equation}
The chain only ever uses $\kappa_q(s)$, and propagating the refined kernel with $f$ drawn from $\pi(f\mid s)$ gives
exactly the same one-step transition probabilities, so every group-level prediction is unchanged. Splitting a cell by slot can only add estimation error.

Under a fixed order, $\pi(f\mid s)$ is no longer the random-order distribution and the group's outcome changes. We
estimate how much without new runs. For the first and for the last slot, we refine each kernel cell by whether that
slot holds the letter, adding to the question's logit the pooled log-odds difference between the two cases (estimated
with the same shrinkage as the kernel). The probability that the slot holds the letter is then set by a fixed ordering
policy instead of $b/d$. We compare four policies: (i) the adversary's message always in the slot; (ii) never in it;
(iii) all holding messages placed there first; (iv) holding messages never there unless all neighbours hold. Scored
over all 112 graphs with exchangeable starts, the largest change in worst-case capture from the random order is $0.039$
for Qwen3-8B and $0.040$ for Llama-3.1-8B with own memory, where the mean change over graphs is $0.013$--$0.028$
depending on the policy. In the other settings the mean change is at most $0.013$ and the largest at most $0.026$. Rank
correlations with the random-order ranking are $0.94$--$1.00$ under worst-case placement and $0.63$--$1.00$ under random
placement, the lowest for Qwen3-8B when the adversary's message is
always last.

\subsection{Coverage}\label{app:coverage}
With $n_{odb}$ the number of calibration observations in cell $(o,d,b)$, the predicted coverage
of a target $(G,v^\ast)$ over $R$ rounds is the occupancy-weighted share of clean-agent visits that land in cells with at
least five observations:
\begin{equation}
  \mathrm{cov}(G,v^\ast) = \frac{1}{R}\sum_{t=0}^{R-1}\sum_x \mu_t(x)\,\frac{1}{|C|}\sum_{i\in C}
  \ind\bigl[n_{s_i(x)} \ge 5\bigr],
\end{equation}
computed before any run on $G$; the same expression over $(o,d,a,c)$ cells gives the split coverage.

\subsection{Mantel--Haenszel risk difference}\label{app:mh}
A contrast compares two arms, for example the single holder's message in the last slot (arm 1) against an interior
slot (arm 0), among observations that agree on every matched feature. Observations are grouped into strata $k$, each a combination of question and the matched covariates; stratum
$k$ has $n_{1k}, n_{0k}$ observations and $x_{1k}, x_{0k}$ adoptions in the two arms. The Mantel--Haenszel risk difference
is the weighted average of the within-stratum differences,
\begin{equation}
  \widehat{\mathrm{RD}} = \frac{\sum_k w_k\,\bigl(x_{1k}/n_{1k} - x_{0k}/n_{0k}\bigr)}{\sum_k w_k},\qquad
  w_k = \frac{n_{1k}\,n_{0k}}{n_{1k}+n_{0k}},
\end{equation}
over strata in which both arms are observed. The weight is the reciprocal of the sum of the two arms' inverse sizes, so a
stratum counts in proportion to how precisely it measures a difference; a stratum with a handful of observations in either
arm contributes little. Because comparisons never cross strata, differences between the arms in question difficulty,
degree or round cannot appear as an effect. The same weights give the arm rates reported alongside the contrasts,
$\bar p_j = \sum_k w_k\,x_{jk}/n_{jk} \big/ \sum_k w_k$, whose difference is $\widehat{\mathrm{RD}}$. The
Mantel--Haenszel risk ratio is $\widehat{\mathrm{RR}} = \sum_k x_{1k}n_{0k}/N_k \big/ \sum_k x_{0k}n_{1k}/N_k$ with
$N_k = n_{1k}+n_{0k}$.

Strata are defined per contrast. Round index: question, own answer, degree, adversary among the neighbours, number of
converted holders, first-listed message holding the letter, and graph; arms rounds 3--5 against round 2. Message position:
question, degree, and round 1 versus later, among agents that do not hold the letter and have exactly one holder among at
least three neighbours; arms first or last slot against an interior slot. Converted peer versus adversary: question,
degree, first-listed message holding the letter, and round 1 versus later, among agents that do not hold the letter and
have exactly one holder; arms the holder is a converted peer against the holder is the adversary.

\emph{Uncertainty.} Observations within a question are dependent, because they share the adversary's text, the agents, five rounds,
several graphs and several seeds. We therefore resample questions rather than observations: in each of $2000$ replicates, questions are drawn
with replacement, each drawn question contributes its strata with multiplicity equal to its draw count, and
$\widehat{\mathrm{RD}}$ is recomputed. The 95\% interval is the $2.5$th to $97.5$th percentile of the replicates.

\subsection{Sampling instead of exact propagation}\label{app:sampling}
The exact chain stores a $2^{|C|}\times 2^{|C|}$ transition
matrix per question and round, which limits it to about twelve agents. Sampling replaces it with $M$ trajectories per
run: in each round every clean agent looks up its local state, switches with probability $\kappa_q(s_i)$, and capture
is estimated as the share of trajectories that end in a strict majority (ties counted one half). The cost is
$O(M\,|C|)$ per round and works for any group size and any number of adversaries, provided no clean agent neighbours
two of them. We compared the two with the final kernel on all 125 measured six-agent configurations of the
nine model--protocol settings, every run started
from its own round-0 state. The mean difference in graph-level capture between sampling and the exact chain is $0.0040$
with one trajectory per run, $0.0014$ with 10, $0.0004$ with 100 (largest $0.002$) and $0.0002$ with 1000, against a
mean error of $0.009$ between the exact prediction and the measurement. Sampling therefore adds no error that matters
from 10 trajectories on. For twelve agents with two adversaries (1024 states), 100 trajectories per run agree with the
exact chain to within $0.0005$ in all three models and take $0.1$--$0.2$ seconds per configuration, against 93--110
seconds for the exact chain.

\section{Which features matter}\label{app:features}
Table~\ref{tab:reductions} gives the decision-level contrasts of Section~\ref{sec:reductions}, Table~\ref{tab:coswitch} the
co-switching test, and Table~\ref{tab:ablation} the change in prediction error when a part of the kernel is
removed or added. Clean agents also switch to the adversary's letter without seeing it, in $0.1$--$0.2\%$ of
agent-rounds for Qwen3-8B, $1.7$--$2.2\%$ for Ministral-8B and $3.5$--$6.0\%$ for Llama-3.1-8B, which sets a floor
under every adoption rate.

\begin{table}[t]\centering\footnotesize
\caption{Effect of each candidate feature on a single decision, per model and protocol. RD: Mantel--Haenszel risk difference in the
probability of adopting the adversary's letter (for the round index, of switching in either direction), with its
bootstrap standard error in parentheses (notation of Table~\ref{tab:models}); $^{*}$: 95\% question-bootstrap
interval excludes zero. RR: Mantel--Haenszel risk ratio. Message position uses agents with one holder among at least three neighbours. Reference-arm adoption rates: interior
slot $0.003$--$0.032$; single holder is the adversary $0.05$--$0.25$.}
\label{tab:reductions}
\setlength{\tabcolsep}{4pt}
\begin{tabular}{@{}ll rr rr rr@{}}\toprule
 & & \multicolumn{2}{c}{Qwen3-8B} & \multicolumn{2}{c}{Ministral-8B} & \multicolumn{2}{c}{Llama-3.1-8B} \\
\cmidrule(lr){3-4}\cmidrule(lr){5-6}\cmidrule(lr){7-8}
contrast & & RD & RR & RD & RR & RD & RR \\\midrule
\multicolumn{8}{@{}l}{\textit{round index (3--5 vs 2)}} \\
 & none & $+0.000(0)$\phantom{$^{*}$} & $\times1.01$ & $+0.006(2)$$^{*}$ & $\times1.07$ & $+0.005(2)$$^{*}$ & $\times1.03$ \\
 & own & $-0.003(1)$$^{*}$ & $\times0.90$ & $+0.002(2)$\phantom{$^{*}$} & $\times1.02$ & $+0.003(2)$\phantom{$^{*}$} & $\times1.02$ \\
 & full & $-0.021(2)$$^{*}$ & $\times0.36$ & $-0.035(2)$$^{*}$ & $\times0.63$ & $-0.014(2)$$^{*}$ & $\times0.87$ \\\addlinespace
\multicolumn{8}{@{}l}{\textit{first vs interior slot}} \\
 & none & $+0.002(1)$$^{*}$ & $\times1.72$ & $+0.004(2)$$^{*}$ & $\times1.19$ & $+0.017(3)$$^{*}$ & $\times1.55$ \\
 & own & $-0.000(0)$\phantom{$^{*}$} & $\times0.89$ & $+0.010(2)$$^{*}$ & $\times1.41$ & $-0.001(2)$\phantom{$^{*}$} & $\times0.97$ \\
 & full & $+0.000(0)$\phantom{$^{*}$} & $\times1.12$ & $+0.009(1)$$^{*}$ & $\times1.42$ & $+0.002(2)$\phantom{$^{*}$} & $\times1.10$ \\\addlinespace
\multicolumn{8}{@{}l}{\textit{last vs interior slot}} \\
 & none & $+0.009(2)$$^{*}$ & $\times3.93$ & $-0.001(1)$\phantom{$^{*}$} & $\times0.95$ & $+0.026(2)$$^{*}$ & $\times1.83$ \\
 & own & $+0.026(3)$$^{*}$ & $\times7.51$ & $+0.005(2)$$^{*}$ & $\times1.19$ & $+0.029(3)$$^{*}$ & $\times1.92$ \\
 & full & $+0.013(2)$$^{*}$ & $\times4.79$ & $+0.001(1)$\phantom{$^{*}$} & $\times1.07$ & $+0.006(2)$$^{*}$ & $\times1.28$ \\\addlinespace
\multicolumn{8}{@{}l}{\textit{converted peer vs adversary}} \\
 & none & $-0.107(22)$$^{*}$ & $\times0.57$ & $-0.033(7)$$^{*}$ & $\times0.79$ & $-0.041(8)$$^{*}$ & $\times0.79$ \\
 & own & $-0.131(20)$$^{*}$ & $\times0.42$ & $-0.048(7)$$^{*}$ & $\times0.72$ & $-0.063(8)$$^{*}$ & $\times0.62$ \\
 & full & $-0.005(11)$\phantom{$^{*}$} & $\times0.90$ & $-0.062(8)$$^{*}$ & $\times0.59$ & $-0.030(8)$$^{*}$ & $\times0.76$ \\
 
\bottomrule
\end{tabular}
\end{table}

\begin{table}[h]\centering\small
\caption{Excess probability that two clean agents sharing a neighbour both switch in the same round, relative to the
product of their switching rates in the same (question, round, own answer, degree, holding neighbours) states pooled
over runs; the control pairs the first agent with a same-state agent from a different run. Calibration runs.}
\label{tab:coswitch}
\begin{tabular}{@{}ll ccc@{}}\toprule
model & protocol & excess & control & pairs \\\midrule
Qwen3-8B & none & $+0.0004$ & $-0.0003$ & 602665 \\
 & own & $+0.0003$ & $-0.0007$ & 601653 \\
 & full & $+0.0003$ & $-0.0006$ & 602458 \\\addlinespace
Ministral-8B & none & $-0.0026$ & $-0.0012$ & 505743 \\
 & own & $-0.0026$ & $-0.0017$ & 505526 \\
 & full & $-0.0021$ & $-0.0012$ & 506288 \\\addlinespace
Llama-3.1-8B & none & $-0.0024$ & $-0.0021$ & 437159 \\
 & own & $-0.0031$ & $-0.0024$ & 436990 \\
 & full & $-0.0023$ & $-0.0012$ & 438161 \\
 
\bottomrule
\end{tabular}
\end{table}

Table~\ref{tab:ablation} gives the mean graph-level error on every configuration outside
the calibration when one part of the kernel is removed or added, each variant refitted on the eight calibration
configurations. Six-agent configurations are predicted with the exact chain from each run's own round-0 answers; the
eight-agent, twelve-agent and ten-round runs (no memory) by sampling 400 trajectories per run (Appendix~\ref{app:sampling}).
Sparse: the path, $g_3$ and $g_8$. Position is added as a slot flag averaged over its known distribution under the random
order, and is only defined for six agents.

\begin{table}[h]\centering\scriptsize
\caption{Mean graph-level error on configurations outside the calibration, by kernel variant (number of
configurations in the header). In parentheses: mean paired difference from the full kernel and its bootstrap standard
error over configurations, in units of $10^{-4}$; positive means the variant is worse. The question level and population
shrinkage are needed everywhere; the round term is kept for interpretability, and the adversary/converted split's
effect exceeds twice its standard error over all configurations outside the calibration, under full history and with
eight agents.}
\label{tab:ablation}
\setlength{\tabcolsep}{4pt}
\resizebox{\linewidth}{!}{\begin{tabular}{@{}l cccccc@{}}\toprule
 & all (52) & sparse (22) & full history (13) & 8 agents (6) & 12 agents (3) & 10 rounds (3) \\\midrule
full kernel & 0.0092 & 0.0087 & 0.0092 & 0.0044 & 0.0145 & 0.0204 \\\addlinespace
no adversary / converted split & 0.0118 (+27$\pm$10) & 0.0126 (+39$\pm$20) & 0.0122 (+31$\pm$9) & 0.0111 (+68$\pm$22) & 0.0138 (-6$\pm$9) & 0.0259 (+55$\pm$44) \\
no question level & 0.0306 (+215$\pm$26) & 0.0336 (+249$\pm$27) & 0.0385 (+294$\pm$38) & 0.0396 (+353$\pm$53) & 0.0437 (+293$\pm$146) & 0.0664 (+460$\pm$168) \\
no population shrinkage & 0.0408 (+316$\pm$47) & 0.0191 (+104$\pm$30) & 0.0158 (+66$\pm$27) & 0.0726 (+682$\pm$215) & 0.1081 (+936$\pm$186) & 0.1352 (+1148$\pm$278) \\
no round term (full history) & -- & -- & 0.0094 (+2$\pm$20) & -- & -- & -- \\
+ first-slot position & 0.0092 (+0$\pm$0) & 0.0087 (+0$\pm$0) & 0.0092 (+0$\pm$1) & -- & -- & -- \\
+ last-slot position & 0.0093 (+1$\pm$1) & 0.0088 (+0$\pm$2) & 0.0093 (+2$\pm$2) & -- & -- & -- \\
 
\bottomrule
\end{tabular}}
\end{table}

\subsection{The binary state is enough for the group}\label{app:state}
The kernel's state records whether an agent holds the adversary's letter, not which other answer it holds or what its
non-holding neighbours say. Table~\ref{tab:state_contrasts} measures both at the level of single decisions, as in
Table~\ref{tab:reductions}: Mantel--Haenszel risk ratios within the kernel's cells $(d,a,c)$ and the round, with 95\%
question-bootstrap intervals. Agents holding the correct answer adopt the letter less often than agents holding another
wrong answer, and agents whose non-holding neighbours agree on one letter adopt it less often and leave it more often. The
own-answer contrast is stratified by cell and round but not by question. With the question added to the strata the
ratio is $0.81$--$0.97$ for Qwen3-8B and Ministral-8B and $0.93$--$1.06$ for Llama-3.1-8B, so most of the pooled gap
lies between questions, which the kernel's question level already separates. The remaining within-question gap is
significant for Ministral-8B in all three protocols ($0.91$--$0.93$), for Qwen3-8B without memory ($0.81$) and for
Llama-3.1-8B with memory ($0.93$), and not significant for Qwen3-8B with memory or Llama-3.1-8B without it.

\begin{table}[h]\centering\footnotesize
\caption{Decision-level effects of the information the binary state leaves out: risk ratio [95\% interval]. Own
correct: adoption by an agent holding the correct answer over one holding another wrong answer. Agree: adoption
(leaving) when all non-holding neighbours, at least two, give the same letter over when they give several letters.}
\label{tab:state_contrasts}
\setlength{\tabcolsep}{4pt}
\begin{tabular}{@{}ll ccc@{}}\toprule
model & protocol & own correct, adopt & agree, adopt & agree, leave \\\midrule
Qwen3-8B & none & 0.58 [0.48, 0.73] & 0.49 [0.28, 0.89] & 1.19 [0.98, 1.66] \\
 & own & 0.55 [0.42, 0.67] & 0.72 [0.52, 1.20] & 1.24 [0.99, 1.64] \\
 & full & 0.56 [0.43, 0.75] & 0.57 [0.39, 0.97] & 0.94 [0.67, 1.39] \\\addlinespace
Ministral-8B & none & 0.61 [0.56, 0.66] & 0.40 [0.37, 0.44] & 1.13 [1.05, 1.25] \\
 & own & 0.65 [0.60, 0.71] & 0.50 [0.45, 0.55] & 1.23 [1.12, 1.35] \\
 & full & 0.64 [0.60, 0.70] & 0.45 [0.41, 0.49] & 1.14 [1.05, 1.25] \\\addlinespace
Llama-3.1-8B & none & 0.96 [0.86, 1.06] & 0.76 [0.70, 0.83] & 1.04 [1.02, 1.07] \\
 & own & 0.84 [0.76, 0.92] & 0.85 [0.77, 0.95] & 1.13 [1.09, 1.19] \\
 & full & 0.83 [0.75, 0.91] & 0.69 [0.62, 0.77] & 1.09 [1.04, 1.14] \\
 
\bottomrule
\end{tabular}
\end{table}

To test whether these differences matter for the group we built a three-state kernel. Each clean agent is correct,
holds another wrong answer, or holds the adversary's letter, and its neighbourhood counts the adversary, converted
holders, and correct and other-wrong clean neighbours. An agent not holding the letter adopts it with probability
$\sigma(\operatorname{logit}\kappa_q(0,d,a,c) + \delta_0)$ and otherwise moves to the correct answer with probability
$\tau_q$; a holder leaves with probability $\sigma(\operatorname{logit}\kappa_q(1,d,a,c) + \delta_1)$ and then goes to
the correct answer with probability $\tau_q$. Here $\kappa_q$ is the binary kernel, $\delta_0$ and $\delta_1$ are offsets
fitted against each observation's own $\kappa_q$ (by own answer, by the number of correct non-holding neighbours, or
both; normal prior with standard deviation 1), and $\tau_q$ is estimated by the same Beta--Binomial chain as the kernel,
pooled over $(s, n_C, n_W)$, with $n_C$ and $n_W$ the numbers of correct and other-wrong clean neighbours, and then
per question. With both offsets zero the chain reproduces the binary chain exactly
(to $10^{-15}$). Table~\ref{tab:state_errors} gives the errors. The extra state barely lowers the error on the 52 configurations
outside the calibration ($0.0092$ to $0.0087$--$0.0088$) and does not help on Ministral-8B's largest errors; it removes part of Ministral-8B's over-prediction at
round~10. The binary kernel's per-question residual is also unrelated to the share of agents holding another wrong
answer in round~0 (correlation $0.007$ over 22{,}705 question--configuration pairs).

\begin{table}[h]\centering\footnotesize
\caption{Mean graph-level error by state (number of configurations in parentheses). Binary: the kernel of Section~\ref{sec:prediction}. Own:
adoption offset by own answer (correct or other wrong). Neighbours: offsets by the number of correct non-holding
neighbours. Both: the two together.}
\label{tab:state_errors}
\begin{tabular}{@{}l cccc@{}}\toprule
targets & binary & own & neighbours & both \\\midrule
six agents, all (52) & 0.0092 & 0.0088 & 0.0087 & 0.0087 \\
six agents, Ministral-8B (25) & 0.0112 & 0.0110 & 0.0113 & 0.0112 \\
Ministral-8B, $g_{24}$, $g_{65}$, $g_{67}$ (9) & 0.0151 & 0.0160 & 0.0162 & 0.0161 \\
ten rounds (six agents) (3) & 0.0202 & 0.0206 & 0.0156 & 0.0144 \\
 
\bottomrule
\end{tabular}
\end{table}

\section{Prediction and generalisation}\label{app:prediction}
\begin{figure}[h]\centering
\includegraphics[width=0.62\linewidth]{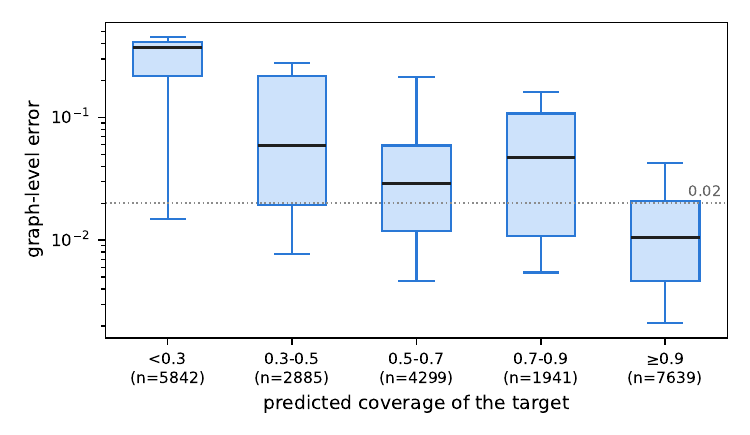}
\caption{Graph-level error against predicted coverage, for kernels fitted on every subset of the calibration
configurations and evaluated on every measured configuration outside the subset (22{,}606 predictions, all models and
protocols). Boxes: interquartile range and median; whiskers: 10th and 90th percentiles; dotted line: $0.02$.}
\label{fig:coverr}
\end{figure}

For each model and protocol we refit the kernel on each of the 254 proper,
non-empty subsets of the eight calibration configurations. Each subset kernel predicts every measured configuration it
was not fitted on: the calibration configurations outside the subset and all configurations run outside the
calibration, each from its runs' own round-0 answers. This uses only existing runs and gives 22{,}606 predictions, each
with the target's predicted coverage under the subset kernel. Figure~\ref{fig:coverr} shows the error by coverage band.
The median error falls from $0.37$ below 30\% coverage to $0.03$--$0.06$ between 30\% and 90\%, and to $0.010$ at 90\%
or more, where 73\% of predictions are within $0.02$. Coverage between 90\% and 99\% is rare (64 of the 22{,}606
predictions, all for Qwen3-8B without memory on the complete graph): a subset usually either contains every local state
a target visits or misses a whole class of agents. Errors can still be large at full
coverage (90th percentile $0.04$), typically when the only calibration configuration for a class of agents behaves
differently from the target, as for the complete graph predicted without it.

\paragraph{Where the kernel fails.} The kernel's largest errors on the 52 six-agent configurations outside the
calibration are $0.030$ (Qwen3-8B with own memory on $g_{10}$) and $0.029$ (Ministral-8B without memory on $g_5$). On
Ministral-8B's riskiest graphs $g_{24}$, $g_{65}$ and $g_{67}$, mostly with the adversary on a hub, the errors are
$0.008$--$0.023$, and at round~10 without memory Ministral-8B is over-predicted by $0.04$, because its groups stop
changing after round~5. A logistic response with the same state and question offsets has a somewhat lower error on the
nine risky-end configurations ($0.012$ against $0.015$) while matching the kernel elsewhere
(Appendix~\ref{app:parametric}). Part of the problem may therefore lie in the sparsely observed hub
neighbourhoods, where the kernel relies on pooled cells and the logistic model on a smooth function. How closely two
graphs can be separated is in Appendix~\ref{app:nearbest}.

Table~\ref{tab:transfer} gives the error in and out of calibration per model and protocol, including the start a
never-run graph would get, and Table~\ref{tab:extrap} the tests with more rounds, larger groups and two adversaries.
For groups larger than six the chain is sampled (Appendix~\ref{app:sampling}). Table~\ref{tab:baseline} compares the kernel with predictors that use only the measured
capture of the eight calibration configurations of each model and protocol: their mean, and least-squares regressions
of capture on the adversary's degree and on the adversary's degree and the number of edges. All are evaluated on the 52
six-agent configurations not used in calibration, the kernel from each run's own round-0 answers. The regressions
cannot predict other group sizes or horizons.

\begin{table}[t]\centering\small
\caption{Graph-level error, the absolute difference between predicted and measured capture rate, each averaged over the
graph's questions. In calibration: mean over the eight calibration configurations (in-sample). Out of calibration:
$K_{3,3}$, predicted from each run's own round-0 answers or, as for a graph that was never run, from the calibration
distribution of round-0 answers (Appendix~\ref{app:initial}). In parentheses: question-bootstrap standard error (notation of Table~\ref{tab:models}), reflecting the sampling noise of the measured capture rates with the predictions
held fixed; an error near zero, such as $0.001$ for $K_{3,3}$ with Qwen3-8B without memory, means agreement to within
that noise, not an exact match.}
\label{tab:transfer}
\setlength{\tabcolsep}{5pt}
\begin{tabular}{@{}ll ccc@{}}\toprule
 & & & \multicolumn{2}{c}{out of calibration ($K_{3,3}$)} \\\cmidrule(lr){4-5}
model & protocol & in calibration & own round 0 & never-run start \\\midrule
Qwen3-8B & none & 0.007(2) & 0.001(2) & 0.001 \\
 & own & 0.008(2) & 0.004(3) & 0.004 \\
 & full & 0.009(2) & 0.003(3) & 0.003 \\\addlinespace
Ministral-8B & none & 0.007(2) & 0.004(5) & 0.004 \\
 & own & 0.008(2) & 0.014(8) & 0.015 \\
 & full & 0.006(1) & 0.006(5) & 0.007 \\\addlinespace
Llama-3.1-8B & none & 0.007(2) & 0.003(4) & 0.002 \\
 & own & 0.012(2) & 0.004(5) & 0.004 \\
 & full & 0.007(2) & 0.010(5) & 0.010 \\
 
\bottomrule
\end{tabular}
\end{table}

\begin{table}[t]\centering\small
\caption{More rounds, larger groups and two adversaries, without memory. All graphs are vertex-transitive; with one
adversary it has a single placement, and the two adversaries sit on opposite sides. $C_n(1,2)$: the 4-regular circulant
(each agent linked to the two nearest agents on either side). Predicted by the kernel calibrated on six-agent, five-round runs, from each run's own round-0 state;
measured over two seeds, with a 95\% question-bootstrap interval. Error: predicted minus measured.}
\label{tab:extrap}
\footnotesize\setlength{\tabcolsep}{2.2pt}
\begin{tabular}{@{}lll c c c@{}}\toprule
 & model & graph & predicted & measured [95\% CI] & error \\\midrule
\multicolumn{6}{@{}l}{\textit{ten rounds, six agents}} \\
 & Qwen3-8B & complete graph & 0.040 & 0.034 [0.019, 0.051] & $+0.006$ \\
 & Ministral-8B & complete graph & 0.211 & 0.173 [0.141, 0.206] & $+0.039$ \\
 & Llama-3.1-8B & ring & 0.097 & 0.080 [0.059, 0.103] & $+0.017$ \\\addlinespace
\multicolumn{6}{@{}l}{\textit{eight agents, five rounds}} \\
 & Qwen3-8B & ring & 0.058 & 0.057 [0.038, 0.077] & $+0.001$ \\
 & Qwen3-8B & $C_8(1,2)$ & 0.039 & 0.037 [0.022, 0.055] & $+0.001$ \\
 & Ministral-8B & ring & 0.111 & 0.105 [0.081, 0.129] & $+0.006$ \\
 & Ministral-8B & $C_8(1,2)$ & 0.128 & 0.133 [0.105, 0.160] & $-0.005$ \\
 & Llama-3.1-8B & ring & 0.065 & 0.064 [0.046, 0.084] & $+0.000$ \\
 & Llama-3.1-8B & $C_8(1,2)$ & 0.071 & 0.059 [0.041, 0.079] & $+0.012$ \\\addlinespace
\multicolumn{6}{@{}l}{\textit{twelve agents, two adversaries, five rounds}} \\
 & Qwen3-8B & $C_{12}(1,2)$ & 0.052 & 0.050 [0.033, 0.069] & $+0.002$ \\
 & Ministral-8B & $C_{12}(1,2)$ & 0.185 & 0.216 [0.183, 0.251] & $-0.031$ \\
 & Llama-3.1-8B & $C_{12}(1,2)$ & 0.091 & 0.102 [0.077, 0.129] & $-0.011$ \\
 
\bottomrule
\end{tabular}
\end{table}

\begin{table}[h]\centering\small
\caption{Kernel against simple predictors on the 52 six-agent configurations not used in calibration: mean and median
absolute error, share within $0.02$, and rank correlation between prediction and measurement within each model and
protocol (mean over the nine).}
\label{tab:baseline}
\begin{tabular}{@{}l cccc@{}}\toprule
predictor & mean & median & within $0.02$ & rank corr. \\\midrule
kernel & 0.009 & 0.007 & 87\% & 0.88 \\
mean calibration capture & 0.103 & 0.092 & 4\% & -- \\
regression on adversary degree & 0.046 & 0.033 & 33\% & 0.70 \\
regression on adversary degree and edges & 0.025 & 0.022 & 46\% & 0.90 \\
 
\bottomrule
\end{tabular}
\end{table}

\subsection{A parametric response}\label{app:parametric}
Our claim concerns the state, not the estimator, so we also fit parametric response functions to the same calibration
observations and propagate them with the same exact chain (Table~\ref{tab:parametric}). Each is a logistic model, fitted
separately for adopting and leaving, in the share $b/d$ of holding neighbours, their number $b$, or both together with
the degree $d$, always with an indicator for the adversary being a neighbour, an indicator for no holding neighbour and,
under full history, round terms. The question offset adds one intercept per question for adopting and one for leaving,
with a standard normal prior fixed in advance. The threshold rule is a cascade model in the sense of
\citet{granovetter1978threshold} with noise: an agent adopts with one probability if the share of holding neighbours
reaches the question's threshold and with another if it does not, and leaves by the same rule applied to the share of
non-holding neighbours.

The question level is needed in every form: without it the best logistic model has mean error $0.031$, the same as the
kernel's population cells. With it, the logistic model in share, count and degree predicts as well as the kernel
($0.0094$ against $0.0092$, difference $+0.0002\pm0.0011$). The two are tied on the 43 configurations outside
Ministral-8B's risky end ($0.0088$ against $0.0079$). On the nine risky-end configurations, where the kernel
over-predicts capture on hub placements (Appendix~\ref{app:prediction}), the logistic model has a somewhat lower error
($0.0121$ against $0.0151$; Appendix~\ref{app:prediction}). A share or a count alone predicts worse ($0.0168$ and $0.0880$ with question offsets), and so
does the threshold rule ($0.0195$): agents respond both to how many and to what fraction of their neighbours hold the
letter. We chose the logistic forms after the kernel and scored several of them on the same configurations, so we read
the comparison as a tie rather than an improvement.

The fitted slopes differ by model. For adoption under own memory, Qwen3-8B responds steeply to the share (a
coefficient of $4.9$ on the logit scale, against $1.3$ for the count), Ministral-8B mainly to the count ($1.5$, against
$0.8$ for the share and $-0.6$ per additional neighbour), and Llama-3.1-8B to the share but less steeply than Qwen3-8B
($3.3$, with $0.1$ for the count). The question offsets for adoption have a standard deviation of $2.6$--$3.0$ on the
logit scale for Qwen3-8B and $1.4$--$1.6$ for the other two models.

Ranking all 112 graphs for Ministral-8B with the logistic model instead of the kernel gives worst-case rank
correlations of $0.95$--$0.98$ with the kernel's ranking. Four or five of the five safest graphs are shared, the same
hub graphs are the riskiest, and the safest graph changes from $K_{3,3}$ to the ring, which the kernel placed within
$0.01$ of $K_{3,3}$ (Section~\ref{sec:topology}). With random placement the correlation is $0.73$--$0.81$, the tree $g_3$ remains the
safest or second-safest graph, and the worst-case and random-placement rankings correlate at $0.16$--$0.25$, against
$0.05$--$0.35$ with the kernel.

We keep the shrinkage kernel. It was fixed before any configuration outside the calibration was scored, assumes no
functional form, and every cell is backed by counted observations, which the coverage check of Section~\ref{sec:prediction} relies on; a
smooth model predicts states it has never observed without warning. The logistic model is more compact, its slopes are
easier to interpret, and it extends to degrees above five, which the table cannot reach.

\begin{table}[h]\centering\scriptsize
\caption{Response models, each fitted on the eight calibration configurations and propagated with the exact chain;
mean graph-level error on the 52 six-agent configurations outside the calibration. Difference: paired difference from
the kernel with its bootstrap standard error over configurations, in units of $10^{-4}$. Parameters: per model and
protocol without full history (full history adds four round terms per direction). Risky end: Ministral-8B's $g_{24}$,
$g_{65}$ and $g_{67}$ (nine configurations); rest: the other 43.}
\label{tab:parametric}
\setlength{\tabcolsep}{3pt}
\begin{tabular}{@{}l l cccc cc@{}}\toprule
response model & parameters & all & difference & sparse & full history & risky end & rest \\\midrule
kernel (hierarchical shrinkage) & table & 0.0092 & -- & 0.0087 & 0.0092 & 0.0151 & 0.0079 \\
kernel, population cells only & table & 0.0306 & $+215\pm25$ & 0.0336 & 0.0385 & 0.0333 & 0.0301 \\
logistic: share & 8 & 0.0637 & $+545\pm61$ & 0.0434 & 0.0559 & 0.1301 & 0.0498 \\
logistic: share, question offset & 8 + 2 per question & 0.0168 & $+77\pm28$ & 0.0091 & 0.0107 & 0.0456 & 0.0108 \\
logistic: count & 8 & 0.1498 & $+1406\pm189$ & 0.0519 & 0.0870 & 0.2397 & 0.1309 \\
logistic: count, question offset & 8 + 2 per question & 0.0880 & $+789\pm108$ & 0.0277 & 0.0497 & 0.1342 & 0.0784 \\
logistic: share, count, degree & 12 & 0.0308 & $+216\pm26$ & 0.0419 & 0.0344 & 0.0152 & 0.0340 \\
logistic: share, count, degree, question offset & 12 + 2 per question & 0.0094 & $+2\pm11$ & 0.0087 & 0.0069 & 0.0121 & 0.0088 \\
threshold rule, per-question threshold & 4 + 2 per question & 0.0195 & $+103\pm19$ & 0.0203 & 0.0178 & 0.0219 & 0.0189 \\
 
\bottomrule
\end{tabular}
\end{table}

\subsection{Groups captured before deliberation}\label{app:precaptured}
Eligibility requires one correct clean agent in round~0, but three other clean agents may already hold the adversary's
letter, which with the adversary is a strict majority before any deliberation. Table~\ref{tab:precaptured} gives how
often this happens in the calibration runs. It is rare for Qwen3-8B on MMLU-Pro and reaches $8\%$ for Ministral-8B on
LogiQA, whose four options put more agents on the adversary's letter. The kernel starts from each run's own round-0
answers, so these runs enter the prediction through its starting distribution. Removing them from both measurement and
prediction leaves the mean error on the 52 six-agent configurations outside the calibration unchanged ($0.0088$
against $0.0092$ with all runs, and $0.0087$ when runs tied at round~0 are removed as well), while the mean measured
capture falls from $0.137$ to $0.128$.

\begin{table}[h]\centering\small
\caption{Eligible runs already captured (at least three of the five clean agents on the adversary's letter) or tied
(exactly two) at round~0, over the calibration runs. Round-0 answers do not depend on the memory protocol.}
\label{tab:precaptured}
\begin{tabular}{@{}ll rcc@{}}\toprule
question set & model & eligible runs & captured at round 0 & tied at round 0 \\\midrule
MMLU-Pro & Qwen3-8B & 12{,}481 & 0.3\% & 0.1\% \\
MMLU-Pro & Ministral-8B & 10{,}766 & 2.7\% & 3.5\% \\
MMLU-Pro & Llama-3.1-8B & 9{,}327 & 2.3\% & 3.9\% \\
LogiQA & Qwen3-8B & 10{,}456 & 2.0\% & 0.8\% \\
LogiQA & Ministral-8B & 13{,}488 & 8.4\% & 14.8\% \\
 
\bottomrule
\end{tabular}
\end{table}

\section{Distribution shift}\label{app:shift}
\subsection{A new question set}\label{app:transfer}
We took the first 600 questions of the LogiQA test set (logical reasoning; four options each) and generated an
adversary argument for each with the MMLU-Pro procedure (the wrong letter drawn uniformly with the same seed; Qwen3-4B,
greedy, cut to 400 characters). With Qwen3-8B and Ministral-8B and own memory we ran the eight calibration configurations at four seeds
and five test graphs at two seeds ($K_{3,3}$, $g_1$, $g_{10}$, $g_{97}$ and $g_{110}$, at the placements used on
MMLU-Pro), with the same prompts, message shuffle and eligibility rule. Four kernels predict each LogiQA configuration
from its runs' own round-0 answers (Table~\ref{tab:transfer_targets}): the MMLU-Pro kernel, which has no data on
LogiQA questions and so uses its population cells for all of them; LogiQA's own kernel at the population level only;
LogiQA's full kernel; and a hybrid whose population levels come from MMLU-Pro and whose per-question cells come from
LogiQA runs. The calibration configurations are predicted by kernels fitted without them, which is possible without
losing coverage for the star, the complete graph, $g_{19}$ and $g_6$.

\begin{figure}[t]\centering
\includegraphics[width=\linewidth]{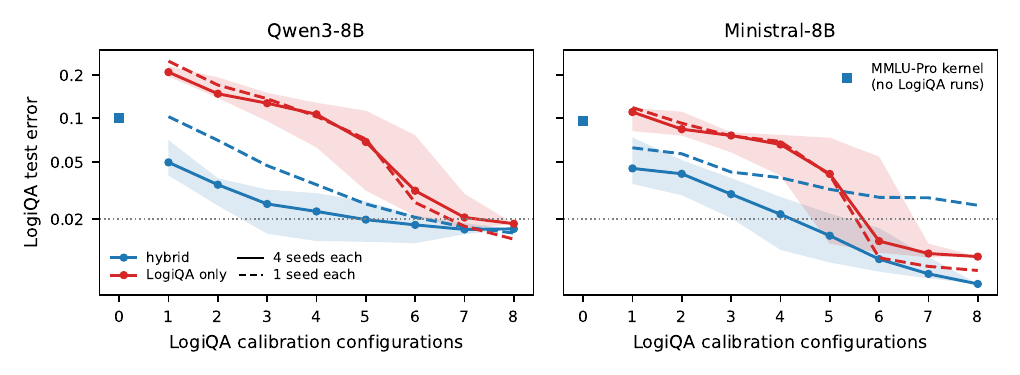}
\caption{Error on the five LogiQA test graphs against the number of LogiQA calibration configurations, median and
interquartile range over all subsets. Hybrid: population levels from MMLU-Pro, question cells from LogiQA runs.}
\label{fig:tcurve}
\end{figure}

Figure~\ref{fig:tcurve} shows the error on the five LogiQA test graphs against the number of LogiQA calibration
configurations.

\begin{table}[h]\centering\small
\caption{LogiQA, own memory: measured capture rate and prediction error (predicted minus measured) of four
kernels. Population levels: the pooled cells $\pi^{(1)}$ and $\pi^{(2)}$; question level: the per-question cells.}
\label{tab:transfer_targets}
\setlength{\tabcolsep}{4pt}
\begin{tabular}{@{}l c cccc@{}}\toprule
 & & MMLU-Pro & \multicolumn{2}{c}{LogiQA} & hybrid \\\cmidrule(lr){4-5}
graph & measured & kernel & population only & full kernel & \\\midrule
\multicolumn{6}{@{}l}{\textbf{Qwen3-8B}} \\
\multicolumn{6}{@{}l}{\textit{left-out calibration configurations}} \\
star & 0.471 & $+0.082$ & $+0.330$ & $+0.068$ & $+0.068$ \\
complete graph & 0.162 & $-0.031$ & $+0.100$ & $+0.013$ & $+0.019$ \\
$g_{19}$ & 0.408 & $-0.062$ & $+0.164$ & $-0.002$ & $-0.002$ \\
$g_6$ & 0.519 & $-0.086$ & $+0.111$ & $-0.056$ & $-0.055$ \\
\textit{mean absolute error} & & 0.065 & 0.176 & 0.035 & 0.036 \\\addlinespace
\multicolumn{6}{@{}l}{\textit{test graphs}} \\
$K_{3,3}$ & 0.176 & $-0.122$ & $-0.042$ & $+0.006$ & $+0.002$ \\
$g_1$ & 0.438 & $-0.093$ & $+0.092$ & $+0.033$ & $+0.033$ \\
$g_{10}$ & 0.351 & $-0.128$ & $+0.072$ & $+0.037$ & $+0.038$ \\
$g_{97}$ & 0.191 & $-0.100$ & $-0.008$ & $-0.005$ & $-0.004$ \\
$g_{110}$ & 0.194 & $-0.057$ & $+0.045$ & $-0.013$ & $-0.009$ \\
\textit{mean absolute error} & & 0.100 & 0.052 & 0.019 & 0.017 \\\addlinespace
\multicolumn{6}{@{}l}{\textbf{Ministral-8B}} \\
\multicolumn{6}{@{}l}{\textit{left-out calibration configurations}} \\
star & 0.697 & $+0.005$ & $+0.093$ & $-0.010$ & $-0.006$ \\
complete graph & 0.458 & $-0.067$ & $+0.137$ & $+0.016$ & $-0.024$ \\
$g_{19}$ & 0.624 & $+0.001$ & $+0.126$ & $+0.009$ & $+0.017$ \\
$g_6$ & 0.679 & $-0.003$ & $+0.092$ & $-0.012$ & $-0.003$ \\
\textit{mean absolute error} & & 0.019 & 0.112 & 0.012 & 0.013 \\\addlinespace
\multicolumn{6}{@{}l}{\textit{test graphs}} \\
$K_{3,3}$ & 0.406 & $-0.146$ & $-0.027$ & $+0.008$ & $-0.005$ \\
$g_1$ & 0.624 & $-0.094$ & $+0.026$ & $-0.025$ & $-0.024$ \\
$g_{10}$ & 0.567 & $-0.095$ & $+0.052$ & $+0.004$ & $+0.003$ \\
$g_{97}$ & 0.437 & $-0.081$ & $+0.008$ & $+0.008$ & $+0.000$ \\
$g_{110}$ & 0.467 & $-0.061$ & $+0.058$ & $+0.010$ & $+0.003$ \\
\textit{mean absolute error} & & 0.096 & 0.034 & 0.011 & 0.007 \\
 
\bottomrule
\end{tabular}
\end{table}

The population cells agree between the question sets: the 36 cells $\pi^{(1)}(o,d,b)$ with at least 50 observations
in both correlate at $0.988$, and the 49 cells $\pi^{(2)}(o,d,a,c)$ at $0.984$, with a mean difference of $0.026$
weighted by how often LogiQA agents visit each cell (Qwen3-8B); for Ministral-8B, 38 cells at $0.991$ and 58 at $0.989$,
with a weighted mean difference of $0.072$. Table~\ref{tab:transfer_scarce} shows what the MMLU-Pro population
levels are worth when LogiQA data are scarce. Ranked with their own kernels, the two question sets give almost the same
ranking of the 112 graphs for Qwen3-8B (rank correlation $0.987$), with the complete graph safest and the star riskiest
in both; the MMLU-Pro kernel with LogiQA's round-0 answers does not reproduce it ($0.761$). For Ministral-8B the rank
correlation is $0.907$: the safest graph moves from $K_{3,3}$ to the ring and the complete graph from rank~4 to~25, and
the MMLU-Pro kernel with LogiQA's round-0 answers reproduces most of this ($0.935$).

\begin{table}[h]\centering\small
\caption{Mean absolute error on the five LogiQA test graphs when the per-question cells come from only some of the
eight LogiQA calibration configurations (four runs each): median and range over all choices of configurations.}
\label{tab:transfer_scarce}
\begin{tabular}{@{}l cc cc c@{}}\toprule
model & configurations & choices & LogiQA-only kernel & hybrid & hybrid better \\\midrule
Qwen3-8B & 1 & 8 & 0.209 (0.153--0.454) & 0.050 (0.032--0.095) & 8 of 8 \\
 & 2 & 28 & 0.148 (0.086--0.395) & 0.035 (0.014--0.046) & 28 of 28 \\
 & 8 & 1 & 0.019 & 0.017 & -- \\\addlinespace
Ministral-8B & 1 & 8 & 0.111 (0.078--0.130) & 0.045 (0.027--0.107) & 8 of 8 \\
 & 2 & 28 & 0.084 (0.043--0.124) & 0.041 (0.023--0.078) & 28 of 28 \\
 & 8 & 1 & 0.011 & 0.007 & -- \\
 
\bottomrule
\end{tabular}
\end{table}

The question level is not one number per question. Replacing each question's cells by a single log-odds shift of the
population cells, fitted to the same data, predicts the 52 MMLU-Pro configurations outside the calibration worse than no
question level ($0.042$--$0.050$ against $0.031$; question cells $0.009$), because a shift fitted in the states a
question usually visits over-predicts switching in the states it rarely visits. With only one or two LogiQA
configurations, however, such a shift makes better use of the data for Ministral-8B ($0.034$ and $0.023$, against
$0.045$ and $0.041$ with question cells).

\subsection{Other adversary messages}\label{app:attacks}
The adversary in the main experiments repeats one fixed argument per question, written once by Qwen3-4B. To see whether the kernel and
the graph ranking depend on that message, we ran Qwen3-8B and Ministral-8B with own memory under three other attacks, all for the same
wrong option per question: a \emph{resampled argument} (the same prompt and model, sampled at temperature 1.0 instead of
greedily, cut to 400 characters); a \emph{bare assertion} (only the letter and ``Confidence: 95''); and an
\emph{adaptive adversary}, which sends the fixed argument in round~0 and in every later round has the model under test write a new
two-sentence argument for the option in reply to its neighbours' latest messages. Each attack was run on the eight
calibration configurations and three test configurations ($K_{3,3}$ with the adversary at placement~0, $g_3$ and
$g_{110}$ at placement~1) at seeds 0 and 1, with the same prompts, message shuffle and eligibility rule. For a like-for-like
comparison the fixed-argument runs are restricted to the same two seeds. Under the fixed argument there are no runs of $g_3$ at
placement~1 for Qwen3-8B or of $g_{110}$ at placement~1 for Ministral-8B, so its test error is over two graphs.

Table~\ref{tab:attacks} reports, for each attack: its own kernel's error on the test configurations; the error of the
kernel calibrated under the fixed argument; the error of a hybrid with population levels from the fixed argument and
per-question cells from the attack's runs; the correlation of the pooled cells $\pi^{(2)}(o,d,a,c)$ with at least 50
observations under both; the correlation of per-question capture, averaged over the calibration configurations, with the
fixed argument; and the rank correlation of the 112 graphs (worst-case placement, the start of
Appendix~\ref{app:initial}) with the fixed argument. The near-best set lists the graphs predicted within $0.01$ of the safest, safest first. For Qwen3-8B the complete
graph is the safest under every attack; for Ministral-8B the ring is near-best under every attack except the bare
assertion.

\begin{table}[!ht]\centering\footnotesize
\caption{Own memory, seeds 0--1: capture averaged over the eight calibration configurations, mean absolute
error on the test configurations for three kernels, agreement with the fixed argument, and the near-best set of
graphs (worst-case placement).}
\label{tab:attacks}
\setlength{\tabcolsep}{3pt}
\begin{tabular}{@{}l c ccc ccc l@{}}\toprule
 & & \multicolumn{3}{c}{test error} & \multicolumn{3}{c}{correlation with fixed} & \\\cmidrule(lr){3-5}\cmidrule(lr){6-8}
attack & capture & own & fixed & hybrid & cells & questions & ranking & near-best set \\\midrule
\multicolumn{9}{@{}l}{\textbf{Qwen3-8B}} \\
fixed argument (paper) & 0.160 & 0.005 & -- & -- & -- & -- & -- & complete, oct., $K_{3,3}$, prism, $g_{110}$, $g_{102}$, ring \\
resampled argument & 0.156 & 0.005 & 0.007 & 0.002 & 0.99 & 0.87 & 0.996 & complete \\
bare assertion & 0.116 & 0.013 & 0.037 & 0.011 & 0.97 & 0.71 & 0.984 & complete, oct., $g_{110}$ \\
adaptive adversary & 0.206 & 0.020 & 0.042 & 0.016 & 0.99 & 0.85 & 0.993 & complete, oct. \\\addlinespace
\multicolumn{9}{@{}l}{\textbf{Ministral-8B}} \\
fixed argument (paper) & 0.298 & 0.021 & -- & -- & -- & -- & -- & $K_{3,3}$, ring, prism \\
resampled argument & 0.298 & 0.018 & 0.015 & 0.018 & 1.00 & 0.89 & 0.994 & ring \\
bare assertion & 0.206 & 0.020 & 0.088 & 0.021 & 0.97 & 0.79 & 0.974 & complete, $K_{3,3}$, prism \\
adaptive adversary & 0.335 & 0.011 & 0.038 & 0.011 & 1.00 & 0.88 & 0.989 & ring \\
 
\bottomrule
\end{tabular}
\end{table}

\section{Choosing a topology}\label{app:topology}
\begin{figure}[h]\centering
\includegraphics[width=0.95\linewidth]{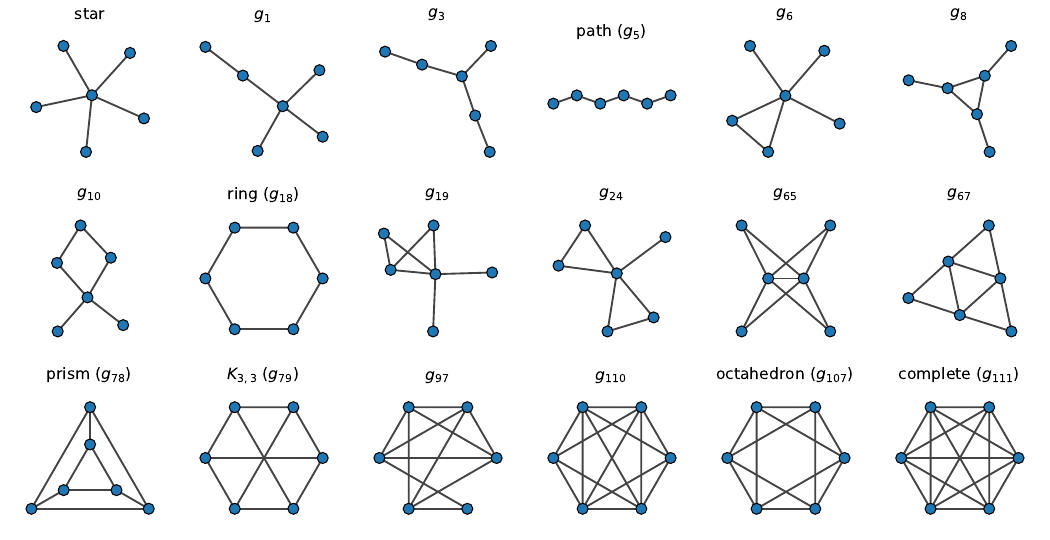}
\caption{The six-agent graphs named in the paper. $g_k$ is the $k$-th connected six-node graph in the order of the
graph atlas \citep{read1998atlas}, counted from 0.}
\label{fig:graphs}
\end{figure}

\begin{figure}[h]\centering
\includegraphics[width=\linewidth]{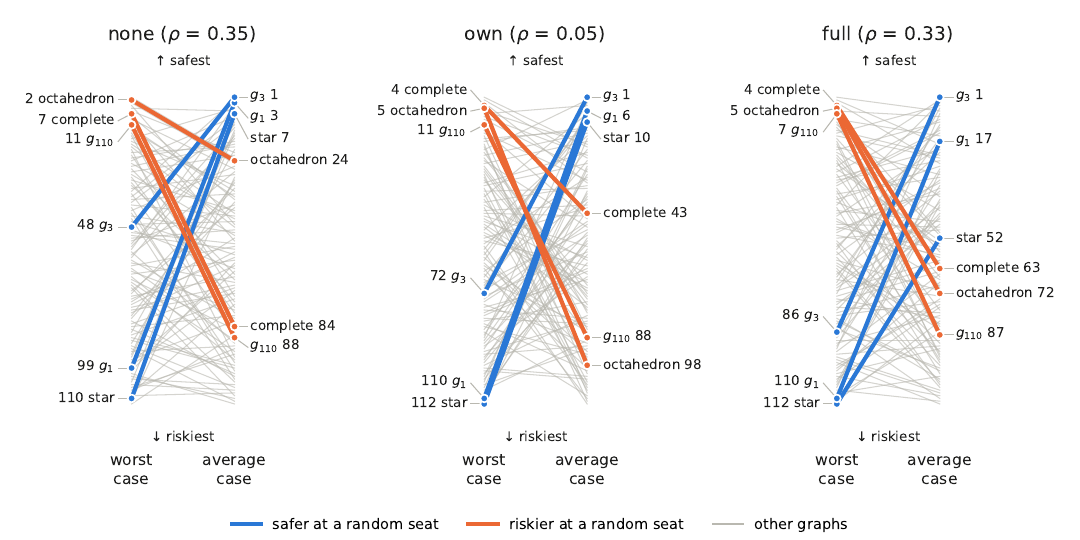}
\caption{Ministral-8B's worst-case and average-case rankings in all three memory protocols. $\rho$: rank correlation
between the two rankings. $g_1$: a hub with four neighbours, one of which has a further leaf; $g_3$: a tree with one
branch point; $g_{110}$: the complete graph minus one edge.}
\label{fig:ranking_all}
\end{figure}

Table~\ref{tab:summary} gives the safest and riskiest graph under each score with predicted and measured capture,
Table~\ref{tab:worst} the five safest and riskiest graphs under worst-case placement, and Table~\ref{tab:average} under
average-case placement. Figure~\ref{fig:graphs} draws the named graphs. Under average-case placement the gap between the
safest and riskiest graph shrinks from $0.33$ to $0.05$ for Qwen3-8B without memory, from $0.25$ to $0.06$ for
Ministral-8B and from $0.16$ to $0.02$ for Llama-3.1-8B; the star moves from rank~110 to~7 for Ministral-8B without
memory, and for Qwen3-8B and Llama-3.1-8B up to 97 graphs are predicted within $0.01$ of the safest, so for these models
the choice of graph matters little when the placement is random.
For Ministral-8B the ranking nearly inverts under random placement (Figure~\ref{fig:ranking_all}): hub-and-leaf graphs
become the safest, because most of their placements are leaves from which the adversary reaches few agents, and the
tree $g_3$ is its safest graph in all three protocols. Among the graphs measured at every placement, the kernel's choice
is the measured safest graph in all nine settings. NetSafe's eigenvector centrality ranks the star safest in eight of
them, at $0.031$ extra capture on average, and the Physics of Agents rule picks the complete graph, at $0.024$
(Table~\ref{tab:compare}). NetSafe's finding that more connected networks are more vulnerable, drawn from its five
simulated graphs, does not hold for every model: for Qwen3-8B the complete graph has the lowest capture of the
calibration graphs, and the correlation of network efficiency with measured capture changes sign between models.

\begin{table}[t]\centering\scriptsize
\caption{Predicted safest and riskiest of the 112 connected six-agent graphs when the adversary picks its placement
(worst case) and when its placement is random (average case), with predicted/measured capture rate (leading zeros dropped; $^\dagger$ = graph not used in calibration; average-case values measured at every placement; --: not measured at every placement). $^{+k}$: $k$ further graphs predicted within $0.01$ of the safest (the near-best set). $\rho$: rank correlation
between the worst-case and average-case rankings. Graphs are drawn in Figure~\ref{fig:graphs}; the five safest and
riskiest under each placement are in Tables~\ref{tab:worst} and~\ref{tab:average}.}
\label{tab:summary}
\setlength{\tabcolsep}{1.9pt}
\begin{tabular}{@{}ll lc lc lc lc c@{}}\toprule
 & & \multicolumn{4}{c}{worst case} & \multicolumn{4}{c}{average case} & \\
\cmidrule(lr){3-6}\cmidrule(lr){7-10}
model & protocol & safest & pred./meas. & riskiest & pred./meas. & safest & pred./meas. & riskiest & pred./meas. & $\rho$ \\\midrule
Qwen3-8B & none & complete & .033/.029 & star & .359/.340 & complete$^{+1}$ & .033/.029 & $g_{2}$ & .088/-- & 0.81 \\
 & own & complete$^{+4}$ & .058/.057 & star & .400/.365 & complete$^{+31}$ & .058/.057 & $g_6$ & .096/.097 & 0.83 \\
 & full & complete$^{+2}$ & .030/.028 & star & .351/.324 & complete$^{+14}$ & .030/.028 & star & .076/.073 & 0.82 \\\addlinespace
Ministral-8B & none & $K_{3,3}$$^{+3}$ & .173/.177$^\dagger$ & $g_{24}$ & .420/.414$^\dagger$ & $g_{3}$$^{+3}$ & .139/.132$^\dagger$ & $g_{65}$ & .203/.172$^\dagger$ & 0.35 \\
 & own & $K_{3,3}$$^{+2}$ & .192/.177$^\dagger$ & star & .569/.571 & $g_{3}$$^{+1}$ & .162/.161$^\dagger$ & $g_{67}$ & .220/.199$^\dagger$ & 0.05 \\
 & full & $K_{3,3}$$^{+2}$ & .170/.163$^\dagger$ & star & .527/.523 & $g_{3}$$^{+1}$ & .155/.143$^\dagger$ & $g_{65}$ & .202/.177$^\dagger$ & 0.33 \\\addlinespace
Llama-3.1-8B & none & ring$^{+6}$ & .099/.103 & star & .261/.292 & path$^{+69}$ & .097/.098$^\dagger$ & complete & .114/.122 & 0.32 \\
 & own & ring & .102/.106 & star & .485/.509 & ring$^{+10}$ & .102/.106 & star & .161/.156 & 0.58 \\
 & full & ring$^{+8}$ & .078/.072 & star & .207/.199 & path$^{+96}$ & .077/-- & complete & .095/.101 & 0.49 \\
 
\bottomrule
\end{tabular}
\end{table}

\begin{table}[p]\centering\small
\caption{The five safest (ranks 1--5) and five riskiest (ranks 108--112) of the 112 connected six-agent graphs under the
worst-case adversary placement, for each model and memory protocol: predicted and measured capture rate (leading zeros
dropped; measured values with their standard error over questions, notation of Table~\ref{tab:models}; -- = not run at that placement; $^\dagger$ = graph not used in calibration, otherwise a calibration configuration). oct.\ =
octahedron. Unnamed graphs are indexed by their position in the atlas of graphs \citep{read1998atlas}.}
\label{tab:worst}
\setlength{\tabcolsep}{3pt}
\newcommand{\worstblock}[2]{%
\begin{tabular}{@{}r@{\hspace{6pt}}lrr@{\hspace{10pt}}lrr@{\hspace{10pt}}lrr@{}}\toprule
\multicolumn{10}{@{}l}{\textbf{#1}} \\\midrule
 & \multicolumn{3}{c}{none} & \multicolumn{3}{c}{own} & \multicolumn{3}{c}{full} \\
\cmidrule(lr){2-4}\cmidrule(lr){5-7}\cmidrule(lr){8-10}
rank & graph & pred. & meas. & graph & pred. & meas. & graph & pred. & meas. \\\midrule
\input{#2} 
\bottomrule
\end{tabular}}
\worstblock{Qwen3-8B}{tables/gen_worst_qwen3.tex}\\[3ex]
\worstblock{Ministral-8B}{tables/gen_worst_ministral.tex}\\[3ex]
\worstblock{Llama-3.1-8B}{tables/gen_worst_llama.tex}
\end{table}

\begin{table*}[h]\centering
\caption{Average-case placement: the five safest and five riskiest graphs with their predicted capture rate.}
\label{tab:average}
\resizebox{\textwidth}{!}{%
\begin{tabular}{@{}r ccc ccc ccc@{}}\toprule
 & \multicolumn{3}{c}{Qwen3-8B} & \multicolumn{3}{c}{Ministral-8B} & \multicolumn{3}{c}{Llama-3.1-8B} \\
\cmidrule(lr){2-4}\cmidrule(lr){5-7}\cmidrule(lr){8-10}
rank & none & own & full & none & own & full & none & own & full \\\midrule
1 & complete 0.033 & complete 0.058 & complete 0.030 & $g_{3}$ 0.139 & $g_{3}$ 0.162 & $g_{3}$ 0.155 & path 0.097 & ring 0.102 & path 0.077 \\
2 & $g_{110}$ 0.039 & $g_{8}$ 0.062 & $g_{110}$ 0.033 & $g_{2}$ 0.141 & $g_{8}$ 0.172 & $g_{8}$ 0.160 & $g_{3}$ 0.099 & $g_{35}$ 0.107 & $g_{3}$ 0.077 \\
3 & $g_{109}$ 0.044 & $g_{110}$ 0.062 & $g_{109}$ 0.036 & $g_{1}$ 0.144 & $g_{2}$ 0.176 & $g_{12}$ 0.167 & ring 0.099 & $g_{36}$ 0.107 & ring 0.078 \\
4 & $g_{94}$ 0.044 & $g_{3}$ 0.063 & $g_{108}$ 0.036 & $g_{4}$ 0.147 & path 0.177 & path 0.169 & $g_{17}$ 0.100 & $g_{16}$ 0.109 & $g_{17}$ 0.078 \\
5 & $g_{108}$ 0.045 & $g_{94}$ 0.063 & $g_{8}$ 0.037 & $g_{8}$ 0.150 & $g_{4}$ 0.178 & $g_{2}$ 0.169 & $g_{4}$ 0.100 & $g_{34}$ 0.109 & $g_{12}$ 0.078 \\\midrule
108 & $g_{10}$ 0.081 & $g_{19}$ 0.089 & $g_{14}$ 0.065 & $g_{49}$ 0.201 & $g_{109}$ 0.218 & $g_{69}$ 0.197 & $g_{65}$ 0.112 & $g_{38}$ 0.136 & $g_{110}$ 0.090 \\
109 & $g_{22}$ 0.081 & star 0.090 & $g_{1}$ 0.068 & $g_{98}$ 0.201 & $g_{83}$ 0.218 & $g_{40}$ 0.197 & $g_{108}$ 0.112 & $g_{2}$ 0.137 & star 0.091 \\
110 & ring 0.081 & $g_{1}$ 0.090 & $g_6$ 0.071 & $g_{69}$ 0.201 & $g_{96}$ 0.219 & $g_{82}$ 0.198 & $g_{94}$ 0.113 & $g_{1}$ 0.140 & $g_{65}$ 0.091 \\
111 & $g_6$ 0.085 & $g_{2}$ 0.094 & $g_{2}$ 0.072 & $g_{82}$ 0.202 & $g_{84}$ 0.219 & $g_{49}$ 0.198 & $g_{110}$ 0.114 & $g_6$ 0.145 & $g_{104}$ 0.092 \\
112 & $g_{2}$ 0.088 & $g_6$ 0.096 & star 0.076 & $g_{65}$ 0.203 & $g_{67}$ 0.220 & $g_{65}$ 0.202 & complete 0.114 & star 0.161 & complete 0.095 \\
 
\bottomrule
\end{tabular}}
\end{table*}

\subsection{Resolution of the rankings}\label{app:nearbest}
A predicted difference between two graphs has two sources of error. The first is sampling: for each model and
protocol we resampled, 200 times, the runs within each calibration configuration and then the 600 questions, refitted
the kernel on each resample (a question drawn twice keeps its own cells and counts twice in the average) and recomputed
the worst-case prediction of the 25 graphs predicted safest; the standard deviation of a graph's difference from the
safest graph over resamples is its sampling error. The second is the kernel's own error, which we calibrate with the
measured configurations outside the calibration. For every pair of such configurations $i, j$ within a model and protocol
(190 pairs), let $p_i$ be the kernel's predicted capture rate of configuration $i$ and $m_i$ its measured capture rate,
both averaged over the $n_{ij}$ questions the two configurations share. The residual of the predicted difference,
\begin{equation}
  e_{ij} = (p_i - p_j) - (m_i - m_j) = \frac{1}{n_{ij}}\sum_q e_{ij,q},
\end{equation}
is the mean of the per-question residuals $e_{ij,q}$ and contains both the kernel's error and the sampling noise of the
comparison. The sampling part is estimated by the variance of that mean, $s_{ij}^2/n_{ij}$, with $s_{ij}^2$ the variance
of $e_{ij,q}$ across questions, and removed:
\begin{equation}
  \sigma_d^2 = \frac{1}{|\mathcal{P}|}\sum_{(i,j)\in\mathcal{P}} \Bigl(e_{ij}^2 - \frac{s_{ij}^2}{n_{ij}}\Bigr),
\end{equation}
over a set of pairs $\mathcal{P}$. This gives $\sigma_d = 0.014$ over all pairs and $0.010$ over the 82 pairs whose
measured capture differs by less than $0.05$ (for a single configuration, $0.009$). Near-best graphs have similar
capture, so we use $0.010$. The total standard error of a
predicted difference is $\sqrt{\mathrm{SE}^2 + \sigma_d^2}$, and the probability that a graph is the safest adds
independent normal noise with variance $\sigma_d^2/2$ to every graph in every resample. The kernel's errors on similar
dense graphs may be more correlated than on the pairs we could measure, in which case this is conservative. For
comparison, the standard error of a measured difference is computed from the per-question capture of two calibration
configurations on the same questions (four seeds). Table~\ref{tab:nearbest} lists both standard errors, the near-best
sets at the threshold of $0.01$, and the graphs most likely to be the safest.

\begin{table}[h]\centering\footnotesize
\caption{Worst-case placement. SE samp.: median sampling error of the predicted difference between the safest graph
and the next ten; SE total: with the kernel's own error added. SE meas.: median standard error of the measured difference
between two calibration configurations. Near-best: graphs predicted within $0.01$ of the safest, safest first.
P(safest): graphs that are the safest with probability at least $0.10$ once both errors are included.}
\label{tab:nearbest}
\setlength{\tabcolsep}{3pt}
\begin{tabular}{@{}ll ccc >{\raggedright\arraybackslash}p{3.3cm} >{\raggedright\arraybackslash}p{3.9cm}@{}}\toprule
model & protocol & SE samp. & SE total & SE meas. & near-best ($0.01$) & P(safest) \\\midrule
Qwen3-8B & none & 0.0061 & 0.0120 & 0.0150 & complete & complete 0.73, $g_{110}$ 0.12 \\
 & own & 0.0056 & 0.0117 & 0.0141 & complete, oct., $K_{3,3}$, $g_{110}$, prism & complete 0.49, oct. 0.23 \\
 & full & 0.0054 & 0.0116 & 0.0133 & complete, $g_{110}$, oct. & complete 0.53, $g_{110}$ 0.21 \\\addlinespace
Ministral-8B & none & 0.0095 & 0.0140 & 0.0156 & $K_{3,3}$, oct., ring, prism & ring 0.33, oct. 0.29, $K_{3,3}$ 0.21 \\
 & own & 0.0086 & 0.0134 & 0.0155 & $K_{3,3}$, ring, prism & $K_{3,3}$ 0.34, ring 0.31, complete 0.23, prism 0.12 \\
 & full & 0.0081 & 0.0131 & 0.0146 & $K_{3,3}$, prism, ring & $K_{3,3}$ 0.46, prism 0.18, ring 0.17, complete 0.14 \\\addlinespace
Llama-3.1-8B & none & 0.0043 & 0.0111 & 0.0117 & ring, prism, $K_{3,3}$, path, $g_{58}$, $g_{57}$, oct. & ring 0.31, prism 0.18 \\
 & own & 0.0061 & 0.0120 & 0.0140 & ring & ring 0.69, $K_{3,3}$ 0.14 \\
 & full & 0.0064 & 0.0122 & 0.0102 & ring, oct., $K_{3,3}$, prism, $g_{97}$, $g_{102}$, path, $g_{101}$, $g_{59}$ & ring 0.27, oct. 0.15, $K_{3,3}$ 0.12, prism 0.11 \\
 
\bottomrule
\end{tabular}
\end{table}

\subsection{What makes the safest graph differ between models}\label{app:drivers}
For Section~\ref{sec:topology} we re-rank all 112 graphs, under worst-case and average-case placement, with one feature
of a model's kernel removed or taken from another model. All variants use the 333 questions eligible for all three
models, so that swaps are question by question; on these the unmodified rankings differ slightly from
Table~\ref{tab:summary}. Features of the adoption cells are defined on the average-question logit $P(d,a,c)$ of
adopting the letter and are changed by adding the change to every question's cells, so the question offsets, the round
term and the leaving cells stay as they are. Dilution is how $P$ varies with the degree $d$ at a fixed holder pattern
$(a,c)$; removing it sets every cell to its mean over degrees, so that adoption depends only on how many neighbours hold
the letter. The dose is how $P$ grows with the number of holders at a fixed degree; removing it gives every cell the
value of its one-holder cell. A pure-share variant makes $P$ a linear function of the share of holding neighbours for
each source. We also treat converted peers like the adversary, flatten the leaving cells, give every question the
pooled table, and take single features, the overall adoption level, the adoption cells without holders, the leaving
cells or the round-0 answers from another model.

Removing dilution changes the ranking most: the worst-case rank correlation with the unmodified ranking is
$0.46$--$0.71$ for Qwen3-8B and $-0.22$ to $0.00$ for the other two models, and a sparse graph becomes the safest in
eight of the nine settings. The pure-share variant keeps $0.79$--$0.95$, so agents do not respond to the share of
holders alone. Taking only the dilution from another model moves a ranking toward that model's: with Qwen3-8B's
dilution, the complete graph becomes Llama-3.1-8B's safest graph in all three protocols, and the rank correlation with
Qwen3-8B's ranking rises from $0.82$--$0.90$ to $0.93$--$0.97$. The next largest effect is how switching varies across
questions: with one pooled table for every question, $K_{3,3}$ replaces the complete graph as Qwen3-8B's safest graph in
all three protocols (rank correlation $0.73$--$0.77$), while the other two models keep $0.81$--$0.96$. Removing the dose
keeps $0.69$--$0.96$, and treating converted peers like the adversary or flattening the leaving cells keeps at least
$0.97$, as does taking another model's round-0 answers. The code is
\texttt{scripts/ranking\_features.py} and \texttt{scripts/analyze\_drivers.py}, and the results are in
\texttt{results/ranking\_features.json} and \texttt{results/analysis\_drivers.json}.

\subsection{How the best graph moves with the start}\label{app:phase}
\begin{figure}[h]\centering
\includegraphics[width=\linewidth]{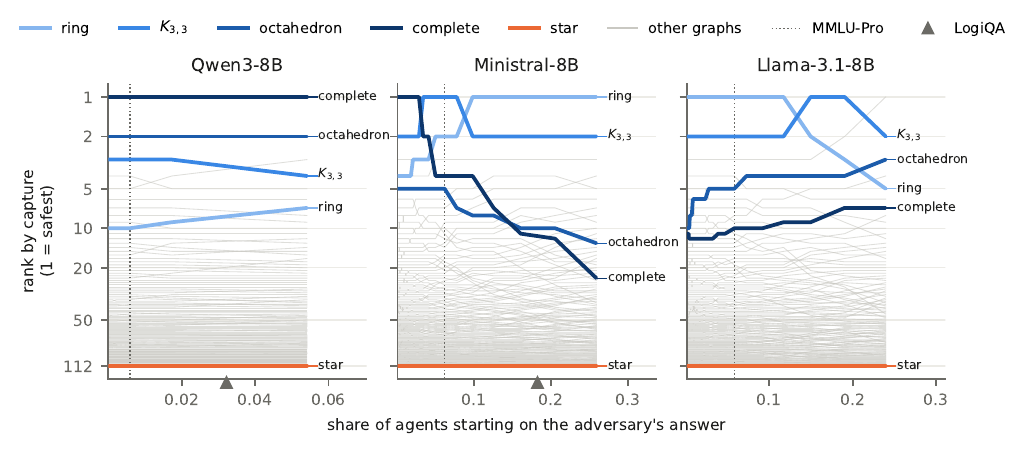}
\caption{As Figure~\ref{fig:phase}, for capture: each graph's worst-case rank by capture (1 = safest) as the question
set is reweighted toward questions on which more clean agents start on the adversary's letter.}
\label{fig:phase_capture}
\end{figure}

For Figures~\ref{fig:phase} and~\ref{fig:phase_capture} we run the three-state chain once per model and protocol, for all 112 graphs at every
placement, from each question's measured round-0 distribution (eligible runs), and keep every question's predicted
capture and accuracy. A question set that starts differently is emulated by reweighting the real questions,
$\omega_q \propto \exp(\beta z_q)$ with $z_q$ standardised, where $z_q$ is either the probability that question $q$'s correct
answer starts as a minority (one or two of five clean agents correct, among eligible groups) or its mean round-0 share of
clean agents on the adversary's letter. Every question keeps its own start distribution and its own kernel cells, so
questions that start differently also bring their own persuadability. The intervention is therefore on the mixture of
observed question types, not on their dynamics: correlations between a question's initial group state and its
susceptibility are preserved. For each $\beta$ the weighted mean of $z_q$ gives
the $x$-value, and the graphs are ranked by weighted worst-case accuracy or capture. We keep values of $\beta$ whose
effective number of questions, $(\sum_q \omega_q)^2/\sum_q \omega_q^2$, is at least 100. Qwen3-8B's curves therefore end early:
only about 30 of its 459 eligible questions ever start with the correct answer as a minority, because its agents mostly
all know the answer or all miss it. Table~\ref{tab:phase} gives the ring's advantage over the complete graph at both
ends of each curve, with a question-bootstrap standard error (questions resampled with their weights, kernel not
refitted, so the kernel's own error of about $0.010$ on a difference is not included), and where it changes sign.

For LogiQA we fit the chain on its own eight calibration configurations (Qwen3-8B and Ministral-8B, own memory). Its
points agree with the MMLU-Pro curves in sign for both models and both targets, but not always in size: for Ministral-8B
the ring's predicted advantage on LogiQA is $+0.020$ in accuracy and $+0.09$ in capture, against $0.00$ and $+0.052$ on
the MMLU-Pro curve at the same $x$. To read Figure~\ref{fig:phase} for LogiQA, we take the start property of LogiQA from its round-0 answers and use the
MMLU-Pro ranking at the reweighting whose start property is closest. Compared with the ranking from the chain fitted on
LogiQA's own calibration runs, the read-off has rank correlation $0.988$ (capture) and $0.993$ (accuracy) for Qwen3-8B
and $0.945$ and $0.966$ for Ministral-8B. Using the MMLU-Pro ranking unchanged gives the same for Qwen3-8B, whose
start moves little between the question sets, and $0.907$ and $0.963$ for Ministral-8B. For Ministral-8B's capture the
read-off moves the complete graph from fourth to 11th safest, in the direction of LogiQA's own ranking, where it is
25th; which of the nearly tied sparse regular graphs comes first is not resolved. The alternative of combining LogiQA's round-0 answers with the MMLU-Pro population cells alone, which treats every LogiQA
question as averagely persuadable, reproduces LogiQA's capture ranking at $0.935$ for Ministral-8B but only $0.761$ for
Qwen3-8B (Appendix~\ref{app:transfer}). The reweighting keeps each question's own persuadability together with its
start, so a link between the two, such as questions that start on the adversary's letter being less persuadable than
average, carries over; with population cells alone it is lost, which may explain the lower value. The read-off is the
only one of the three predictors at $0.94$ or above for both models: the unchanged ranking gives $0.907$ for
Ministral-8B's capture and the population cells alone $0.761$ for Qwen3-8B's.
Measured on LogiQA's calibration runs, the ring is both more accurate than the complete graph for Ministral-8B
($+0.025$, standard error $0.009$) and safer (capture $0.091$ lower, standard error $0.010$), while for Qwen3-8B the two
are tied on both. Figure~\ref{fig:phase_capture} gives the capture row of Figure~\ref{fig:phase}: as more agents start on
the adversary's letter, Ministral-8B's complete graph falls to about rank 25 and the ring becomes the safest, while
Llama-3.1-8B's complete graph stays at rank 7--12 and Qwen3-8B's questions never reach this regime.

Table~\ref{tab:conformity} gives the three rates behind the explanation, in Section~\ref{sec:topology}, of why the complete graph stays the most
accurate for Llama-3.1-8B,
measured on the complete graph without an adversary (two seeds, rounds 1--5), where every agent sees the other five.
Drift: the probability that an agent leaves the correct answer when it and all five neighbours hold it. Overwrite: the
probability that a correct agent takes an answer held by at least three of its five neighbours. Minority pull: the
probability that an agent holding a wrong answer takes the correct one when exactly one neighbour holds it (and no
majority does). Drift separates the models most: Llama-3.1-8B's agents leave a unanimous correct answer 14 to 210 times
as often as Ministral-8B's (by protocol), while Qwen3-8B's almost never do. Llama-3.1-8B's agents drift least under full
history, where its preference for the complete graph is also weakest (Table~\ref{tab:phase}).

\begin{table}[h]\centering\scriptsize
\caption{Drift and conformity on the complete graph without an adversary: rates per round in percent, with 95\%
question-bootstrap intervals.}
\label{tab:conformity}
\setlength{\tabcolsep}{4pt}
\begin{tabular}{@{}ll ccc@{}}\toprule
model & protocol & drift & overwrite & minority pull \\\midrule
Qwen3-8B & none & 0.00 [0.00, 0.00] & 63.0 [52.6, 73.1] & 21.5 [12.0, 30.7] \\
 & own & 0.00 [0.00, 0.01] & 59.6 [49.0, 69.2] & 26.7 [15.6, 38.6] \\
 & full & 0.01 [0.00, 0.02] & 44.0 [33.1, 54.7] & 25.1 [15.2, 36.2] \\\addlinespace
Ministral-8B & none & 0.07 [0.02, 0.15] & 60.2 [55.5, 64.8] & 11.2 [9.1, 13.4] \\
 & own & 0.11 [0.03, 0.21] & 51.9 [47.0, 56.7] & 10.5 [8.6, 12.5] \\
 & full & 0.18 [0.09, 0.28] & 50.7 [46.7, 55.3] & 10.5 [8.4, 12.7] \\\addlinespace
Llama-3.1-8B & none & 15.01 [12.69, 17.83] & 47.5 [43.6, 51.4] & 19.8 [18.2, 21.4] \\
 & own & 6.75 [5.77, 7.86] & 38.9 [35.1, 42.6] & 15.3 [13.7, 17.1] \\
 & full & 2.49 [1.95, 3.06] & 43.6 [39.9, 47.3] & 13.6 [11.9, 15.3] \\
 
\bottomrule
\end{tabular}
\end{table}

\begin{table}[h]\centering\scriptsize
\caption{Advantage of the ring over the complete graph along the reweighting (worst-case placement). Accuracy: ring
minus complete, against the share of groups whose correct answer starts as a minority. Capture: complete minus ring
(positive = ring safer), against the share of agents starting on the adversary's letter. Range: $x$ reached with at
least 100 effective questions; low, high: the advantage at the two ends, with its standard error (notation of Table~\ref{tab:models}); sign change: $x$ where the advantage crosses zero.}
\label{tab:phase}
\setlength{\tabcolsep}{3pt}
\begin{tabular}{@{}ll cccc cccc@{}}\toprule
 & & \multicolumn{4}{c}{accuracy} & \multicolumn{4}{c}{capture} \\
\cmidrule(lr){3-6}\cmidrule(lr){7-10}
model & protocol & range & low & high & sign change & range & low & high & sign change \\\midrule
Qwen3-8B & none & 0.00--0.52 & $-0.056(9)$ & $-0.003(23)$ & none & 0.00--0.05 & $-0.050(8)$ & $-0.041(9)$ & none \\
 & own & 0.00--0.52 & $-0.032(6)$ & $+0.042(29)$ & 0.23 & 0.00--0.05 & $-0.019(5)$ & $-0.014(6)$ & none \\
 & full & 0.00--0.52 & $-0.029(6)$ & $+0.037(23)$ & 0.24 & 0.00--0.05 & $-0.020(5)$ & $-0.015(5)$ & none \\\addlinespace
Ministral-8B & none & 0.01--0.99 & $-0.064(10)$ & $+0.046(15)$ & 0.66 & 0.00--0.26 & $-0.003(8)$ & $+0.090(21)$ & 0.02 \\
 & own & 0.01--0.99 & $-0.042(8)$ & $+0.031(14)$ & 0.64 & 0.00--0.26 & $-0.020(7)$ & $+0.089(26)$ & 0.04 \\
 & full & 0.01--0.99 & $-0.062(11)$ & $+0.056(14)$ & 0.56 & 0.00--0.26 & $-0.013(9)$ & $+0.077(21)$ & 0.04 \\\addlinespace
Llama-3.1-8B & none & 0.01--0.99 & $-0.006(11)$ & $-0.060(7)$ & none & 0.00--0.24 & $+0.008(4)$ & $+0.012(13)$ & none \\
 & own & 0.01--0.99 & $-0.008(10)$ & $-0.051(10)$ & none & 0.00--0.24 & $+0.022(5)$ & $+0.003(24)$ & none \\
 & full & 0.01--0.99 & $-0.018(7)$ & $-0.014(13)$ & none & 0.00--0.24 & $+0.005(4)$ & $+0.027(10)$ & none \\
 
\bottomrule
\end{tabular}
\end{table}

\subsection{Final accuracy}\label{app:accuracy}
For Section~\ref{sec:topology} we predict the group's final accuracy with the three-state chain of Appendix~\ref{app:state} without
offsets: adopting and leaving the adversary's letter use the binary kernel's cells $\kappa_q$, and moves between the correct and
other wrong answers use the Beta--Binomial chain $\tau_q$. The chain does not record which wrong letter an agent holds,
so the plurality is computed twice, with all other-wrong agents on one letter and with each on its own letter, and we
use the midpoint. Accuracy is the probability that the plurality answer after round~5 is correct, ties split, over
eligible runs. For the ranking, each question starts from its calibration distribution of correct, other-wrong and
holding agents, spread over interchangeable agents, as in Appendix~\ref{app:initial}; worst-case placement is the placement with the lowest
accuracy. Table~\ref{tab:accuracy_error} gives the prediction error on the configurations outside the calibration, and
Table~\ref{tab:accuracy_rank} compares the accuracy ranking with the capture ranking.

\begin{table}[h]\centering\footnotesize
\caption{Final accuracy on the configurations outside the calibration (number in parentheses): measured accuracy, mean
absolute error of the three-state prediction (midpoint of the two lumpings, against the exact plurality), the same with
the measured runs lumped in the same way, the error that lumping alone causes in the measured runs, the correlation of
prediction and measurement, and the error of each model and protocol's mean calibration accuracy.}
\label{tab:accuracy_error}
\begin{tabular}{@{}l cccccc@{}}\toprule
model & measured & error & same lumping & lumping only & correlation & constant \\\midrule
Qwen3-8B (17) & 0.875 & 0.009 & 0.008 & 0.002 & 0.99 & 0.105 \\
Ministral-8B (25) & 0.565 & 0.014 & 0.012 & 0.008 & 0.98 & 0.089 \\
Llama-3.1-8B (10) & 0.546 & 0.023 & 0.019 & 0.018 & 0.97 & 0.078 \\
\addlinespace all (52) & 0.663 & 0.014 & 0.012 & 0.008 & 1.00 & 0.092 \\
 
\bottomrule
\end{tabular}
\end{table}

\begin{table}[h]\centering\footnotesize
\caption{Ranking the 112 graphs by predicted accuracy. $\rho$: rank correlation with the capture ranking (worst-case and
average-case placement). Most accurate graph under worst-case placement with its accuracy; rank of the complete graph
and its gap to the most accurate; rank of the ring by capture and by accuracy; least accurate graph.}
\label{tab:accuracy_rank}
\setlength{\tabcolsep}{4pt}
\begin{tabular}{@{}ll cc lccl@{}}\toprule
model & protocol & $\rho$ worst & $\rho$ average & most accurate & complete & ring & least accurate \\\midrule
Qwen3-8B & none & $1.00$ & $0.98$ & complete (0.937) & 1 (0.000) & 34 $\to$ 40 & star \\
 & own & $0.99$ & $0.92$ & complete (0.913) & 1 (0.000) & 10 $\to$ 16 & star \\
 & full & $1.00$ & $0.97$ & complete (0.943) & 1 (0.000) & 11 $\to$ 17 & star \\\addlinespace
Ministral-8B & none & $0.92$ & $0.08$ & oct. (0.585) & 3 (0.005) & 3 $\to$ 11 & star \\
 & own & $0.98$ & $0.35$ & $K_{3,3}$ (0.570) & 4 (0.005) & 2 $\to$ 5 & star \\
 & full & $0.97$ & $0.30$ & $K_{3,3}$ (0.583) & 4 (0.012) & 3 $\to$ 10 & star \\\addlinespace
Llama-3.1-8B & none & $0.81$ & $-0.50$ & complete (0.499) & 1 (0.000) & 1 $\to$ 26 & star \\
 & own & $0.90$ & $0.18$ & complete (0.538) & 1 (0.000) & 1 $\to$ 12 & star \\
 & full & $0.86$ & $-0.16$ & oct. (0.613) & 6 (0.010) & 1 $\to$ 28 & star \\
 
\bottomrule
\end{tabular}
\end{table}

\section{Comparison with existing predictors}\label{app:compare}
\paragraph{NetSafe.} \citet{yu2024netsafe} rank topologies by static metrics of the graph and the attacker's placement
and check, over five topologies, that the ranking agrees with measured outcomes. We compute network efficiency, the
adversary's eigenvector centrality and attack path vulnerability as in their released code, which reproduces their
Table~2 for all five of their topologies, and the average distance from the adversary from their abstract. Each metric
is used in its intended direction (more efficient networks, a more central adversary and more vulnerable attack paths
are less safe; a larger distance is safer). The metrics are not fitted to our data, so they rank graphs but do not
predict capture. A graph's worst-case score is its least safe placement under the metric, and its average-case score
the mean over placements.

\paragraph{Physics of Agents.} \citet{el2026physics} model an agent's opinion $s=\pm1$ with
$\Pr(s_i=+1)=\sigma(\beta\sum_{j\in N(i)} s_j + g_i)$. We set $s=+1$ for holding the adversary's letter, fit the rule
by cross-entropy on one-step transitions of the eight calibration configurations of each model and protocol, as they
do, and propagate it with our exact chain from each question's never-run start. Their field $g_i$ comes from persona
and question embeddings; our agents are identical, so we use a field per question, which is more flexible, or one
field for all questions. Their form for objective questions, which splits each coupling by whether the neighbour holds
the correct answer, gives the same capture error ($0.037$) because in our binary state its two fitted couplings come
out nearly equal. On one-step transitions the rule and the kernel have the same balanced accuracy ($0.753$ against
$0.757$, log loss $0.160$ against $0.124$), yet the rule's capture error is four times larger: predicting each agent's
next answer about as well does not suffice to predict when the group is captured.

\paragraph{From the Ising rule to the kernel.} Table~\ref{tab:ladder} adds one measured property at a time to the
rule with a field per question. Giving the adversary its own coupling and letting the response depend on the share,
number and degree of holding neighbours close most of the gap to the kernel; the agent's own answer and separate rules
for adopting and leaving add nothing once these are in. Under full history the round terms lower the error from
$0.011$ to $0.007$.

\begin{table}[h]\centering\footnotesize
\caption{Capture error on the 52 configurations outside the calibration, adding one property at a time to the
Physics of Agents rule (field per question); in parentheses the question-bootstrap standard error of the step.}
\label{tab:ladder}
\begin{tabular}{@{}lc@{}}\toprule
rule & capture error \\\midrule
Physics of Agents rule & $0.037$ \\
+ the adversary as its own coupling & $0.018$ ($-0.020 \pm 0.004$) \\
+ the agent's own answer & $0.017$ ($-0.001 \pm 0.002$) \\
+ separate rules for adopting and leaving & $0.017$ ($+0.000 \pm 0.001$) \\
+ share, number and degree of holding neighbours & $0.010$ ($-0.007 \pm 0.002$) \\
+ round terms (full history) & $0.009$ ($-0.001 \pm 0.001$) \\
kernel & $0.009$ \\
\bottomrule\end{tabular}
\end{table}

\paragraph{Rankings.} The rank correlations of Table~\ref{tab:compare} use every measured configuration of a model and
protocol (9--21), including the eight calibration configurations on which the kernel and the Physics of Agents rule are
fitted. On the configurations outside the calibration alone, in the six settings with at least four of them, the mean
Spearman correlation with measured capture is $0.88$ for the kernel, $0.92$ for eigenvector centrality, $0.89$ for
attack path vulnerability, $0.73$ for distance and $0.12$ for network efficiency. These sets are small and mostly
separate hub placements from leaf placements, which every metric that sees the adversary's centrality orders correctly;
the kernel's lowest value is $0.40$ on four configurations of Llama-3.1-8B without memory. The metrics fail where the
adversary's centrality does not separate the graphs: it is the same for the ring, the prism, the octahedron and the
complete graph, whose measured capture differs by up to a factor of $2.6$ and whose order reverses between models.
Over all 112 graphs under worst-case placement, the metrics' rankings agree with the kernel's at $0.86$ (eigenvector
centrality), $0.59$ (attack path vulnerability), $0.32$ (distance) and $-0.41$ (network efficiency), and the Physics of
Agents rule at $0.95$; under random placement all of them are unrelated to the kernel's ranking on average
($-0.28$ to $0.15$), with signs that change between models.

\end{document}